\documentclass[12pt,a4paper]{elsarticle}
\usepackage[colorlinks,citecolor=blue,linktoc=all,linkcolor=cyan]{hyperref}
\usepackage{graphicx}
\usepackage[T1]{fontenc}
\usepackage{mathrsfs}             
\usepackage{slashed}              
\usepackage{amsmath}
\usepackage{amssymb}
\usepackage{amsbsy}  
\usepackage{multirow}
\usepackage{amsfonts} 
\usepackage{anyfontsize} 
\usepackage{tikz}
\usepackage{tikz-3dplot}

\usepackage{wasysym} 
\usepackage{booktabs} 

\numberwithin{equation}{section}
\numberwithin{table}{section}
\numberwithin{figure}{section}
\providecommand{\keywords}[1]{\textbf{Keywords:} #1}    
\usepackage{amsmath, amssymb} 
\usepackage{geometry}
\usepackage{graphicx}
\usepackage{subcaption}
\usepackage{hyperref}

\usepackage{booktabs}
\usepackage{makecell}
\usepackage{siunitx}
\usepackage[normalem]{ulem}  
\usepackage{xcolor}         
\usepackage{tabularx}
\begin{document}
\begin{frontmatter}
\title{Resolving the \(\theta_{23}\)–\(\delta_{\rm CP}\) octant degeneracy via spectral decoupling: analytical prospects for dual-baseline Huizhou neutrino beams to JUNO and CJPL
}
\author[1,2]{Keyu Han}
\author[3]{Zhiyi Chen}
\author[4]{Xiangpan Ji}
\author[1,2]{Shaomin Chen}
\address[1]{Center for High Energy Physics, Tsinghua University, Beijing 100084, China}
\address[2]{Department of Engineering Physics, Tsinghua University, Beijing 10084, China}
\address[3]{Tsinghua International School, Beijing 10084, China}
\address[4]{School of Physics, Nankai University,Tianjin, China, 300071}

\begin{abstract}
The neutrino mixing angle \(\theta_{23}\) exhibits the well‑known octant degeneracy: swapping \(\theta_{23}\leftrightarrow\pi/2-\theta_{23}\) may be nearly compensated by an adjustment of \(\delta_{\rm CP}\), yielding nearly indistinguishable oscillation spectra. We study a prospective dual‑baseline, dual‑energy accelerator neutrino configuration at Huizhou: a sub‑GeV \(\bar{\nu}_\mu\) beam aimed at the JUNO detector and a GeV‑scale \(\nu_\mu\) beam aimed at a detector located at the China Jinping Underground Laboratory (CJPL). The two baselines provide complementary regimes of weak and strong Earth matter effects. We develop an analytical spectral‑decoupling formalism based on common‑phase‑offset spectral pairings and investigate favorable phase‑window choices to break this \(\delta_{\rm CP}\)‑driven compensation and resolve the \(\theta_{23}\) octant, with particular focus on the challenging parameter regime near maximal mixing.
\end{abstract}

\end{frontmatter}
\keywords{neutrino oscillations; octant degeneracy; matter effects; spectral decoupling; multi‑facility neutrino synergy}

\section{Introduction}

The neutrino mixing angle \(\theta_{23}\) and the CP-violating phase \(\delta_{\rm CP}\) remain the least well-determined parameters in the Pontecorvo–Maki–Nakagawa–Sakata (PMNS) lepton mixing matrix. Solar and reactor neutrino experiments have tightly constrained \(\theta_{12}\) and \(\theta_{13}\) to the few-percent level. In contrast, the octant degeneracy of \(\theta_{23}\), together with weak constraints on \(\delta_{\rm CP}\), constitutes one of the central open problems in three-flavor neutrino oscillation physics. These uncertainties also limit searches for physics beyond the Standard Model (SM) \cite{Esteban:2024, Giganti:2018}.

The value of \(\theta_{23}\) carries special theoretical weight for flavor models. Quark mixing follows the hierarchical pattern of the Cabibbo–Kobayashi–Maskawa (CKM) matrix, whereas the lepton sector features \(\theta_{23}\) near the maximal-mixing point. Many flavor-symmetry frameworks, including \(A_4\), \(S_4\), \(\Delta(27)\), tribimaximal mixing, and related doublet constructions, predict \(\theta_{23}=45^\circ\) \cite{Altarelli:2010gt}. A robust measurement of \(\sin^2\theta_{23}\) away from 0.5, together with an unambiguous determination of its octant, would rule out broad classes of these models and constrain the pattern of flavor-symmetry breaking. In the \(\nu_\mu\)–\(\nu_\tau\) basis, the flavor composition of the mass eigenstate \(\nu_3\) is governed by \(\sin^2\theta_{23}\) and \(\cos^2\theta_{23}\): \(\nu_3\) is \(\nu_\mu\)-dominated for \(\sin^2\theta_{23}>0.5\) and \(\nu_\tau\)-dominated for \(\sin^2\theta_{23}<0.5\). This assignment shapes the oscillation spectra of atmospheric and accelerator neutrinos and is a critical input for upcoming long-baseline programs, including the Deep Underground Neutrino Experiment (DUNE) and Tokai-to-Hyper-Kamiokande (T2HK) \cite{DUNE:2016hlj, HK:2015xww}. Nonstandard neutrino interactions (NSI) can distort the effective mixing angle and mimic a departure from maximal mixing \cite{Blennow:2016jkn}; therefore, improved sensitivity to \(\theta_{23}\) is essential to distinguish genuine flavor-symmetry breaking from apparent shifts induced by NSI.

Separately, leptonic CP violation associated with \(\delta_{\rm CP}\) is a central target of the field. CP violation is firmly established in the quark sector, yet the Standard Model does not require leptonic CP violation to exist. In three-flavor neutrino oscillations, \(\delta_{\rm CP}=0,\pi\) corresponds to CP conservation, while intermediate values produce different oscillation probabilities for neutrinos and antineutrinos. A nonzero \(\delta_{\rm CP}\) would carry important implications for leptogenesis, since quark-sector CP violation alone cannot account for the observed baryon asymmetry of the Universe. This connection is, however, indirect: the PMNS Dirac phase does not directly equal the CP asymmetry governing heavy right-handed neutrino decays, as Majorana phases also enter. Oscillation experiments alone cannot determine whether neutrinos are Majorana or Dirac particles. Complementary searches with \(0\nu\beta\beta\) decay are required to constrain Majorana phases and test flavor-model predictions that relate \(\delta_{\rm CP}\) to those phases. Other beyond-the-SM effects, including nonunitary mixing, sterile neutrinos, and Lorentz violation, can modify the CP interference term, shift fitted oscillation observables, or produce inconsistent parameter determinations across different baselines. In this work, \(\delta_{\rm CP}\) enters primarily as a compensating nuisance parameter that can obscure the octant of \(\theta_{23}\); we do not aim to measure or constrain \(\delta_{\rm CP}\) itself.

This correlation between \(\theta_{23}\) and \(\delta_{\rm CP}\) forms part of the well-known eightfold family of oscillation degeneracies \cite{Barger:2001yr}. The \(\nu_\mu\to\nu_\mu\) disappearance channel constrains primarily \(\sin^2 2\theta_{23}\) and cannot distinguish \(\theta_{23}\) from \(\pi/2-\theta_{23}\). In the \(\nu_\mu\to\nu_e\) appearance amplitude, the interference term depends jointly on \(\sin^2\theta_{23}\) and \(\delta_{\rm CP}\). One may compensate for an incorrect octant assignment by adjusting \(\delta_{\rm CP}\) to yield nearly identical energy spectra. In vacuum, the underlying structure is simple: the CP-dependent interference term in the appearance probability is proportional to $\sin 2\theta_{23}$ and contains both $\cos\delta_{\rm CP}$ and $\sin\delta_{\rm CP}$ contributions. Since \(\sin 2\theta_{23}\) is invariant under the octant swap, disappearance measurements by themselves provide almost no power to resolve the octant.

Multiple strategies have been proposed to lift this degeneracy: comparing neutrino and antineutrino event rates, exploiting Earth matter effects, and combining spectra sampled at distinct oscillation maxima all help disentangle the parameter compensation. Even so, sensitivity degrades rapidly near maximal mixing, where the octant ambiguity becomes hardest to resolve. Matter effects themselves couple strongly to the mass ordering, so the ordering, octant, and \(\delta_{\rm CP}\) must be treated self-consistently within a joint fit \cite{DUNE:2020jqi}. Global oscillation fits combine reactor, atmospheric, and accelerator data: reactor measurements constrain \(\theta_{13}\), disappearance data constrain \(\sin^2 2\theta_{23}\), and appearance data encode the correlations between the octant and \(\delta_{\rm CP}\). If \(\theta_{23}\) were exactly maximal, the octant ambiguity would vanish entirely. New-physics effects such as NSI or nonunitary mixing can regenerate effective octant–CP correlations, while systematic uncertainties remain a limiting factor for future accelerator neutrino programs.

Current global oscillation data have not yet provided a definitive determination of the \(\theta_{23}\) octant. Sensitivity projections for upcoming long-baseline programs show that octant discrimination remains particularly challenging near \(\sin^2\theta_{23}\simeq 0.5\) \cite{Fukasawa:2016yue}.

Against this backdrop, the Jiangmen Underground Neutrino Observatory (JUNO), the China Jinping Underground Laboratory (CJPL), and the two major national accelerator facilities in Huizhou, Guangdong Province, China, namely the High Intensity Heavy Ion Accelerator Facility (HIAF) and the China Initiative Accelerator Driven System (CiADS) \cite{Yang:2013yeb, Cai:2023caf}, offer complementary capabilities to resolve the \(\theta_{23}\) octant ambiguity.

We emphasize that while the accelerator infrastructure of HIAF and CiADS exists, dedicated neutrino beamlines, target stations, and associated instrumentation would need to be constructed for the physics program considered here. Our innovation lies not in the existing accelerator hardware, but in the concept of these dedicated neutrino beamlines and the two-baseline physics program explored in this work. Comprehensive physics validation would also be required for full practical realization. CiADS features a 500 MeV proton linac (upgradable to 600 MeV, with tunnel reserve for a 1.5 GeV stage); with a dedicated neutrino beamline, it can produce antineutrino spectra peaking at 200–400 MeV. HIAF delivers pulsed proton beams up to 9.3 GeV, configurable to generate tunable neutrino beams spanning 0.5–3 GeV for long-baseline oscillation measurements \cite{Zheng:2022ppx}. We note that the original design specification of HIAF allows proton energies up to 12.5 GeV; if this full performance can be realized, the accessible neutrino energy range may extend to 4 GeV. With potential future accelerator upgrades and dedicated neutrino beamline development, CiADS could provide a sub-GeV antineutrino beam targeting the first vacuum
oscillation maximum at JUNO (approximately 0.54 GeV), while HIAF could support a long-baseline neutrino program covering the first and second oscillation maxima at CJPL.

When combined, the sub-GeV antineutrino short-baseline beam and the GeV-scale long-baseline neutrino beam yield a key strength of this configuration: they simultaneously probe oscillation spectra subject to weak and strong Earth matter effects, which can break the \(\delta_{\rm CP}\)-driven compensation that plagues single-baseline analyses near maximal mixing. We call the strategy of suppressing this CP-driven parameter degeneracy by exploiting spectral orthogonality across different matter-effect regimes \emph{spectral decoupling}.

\begin{figure}[htbp]
\centering
\includegraphics[width=0.9\textwidth]{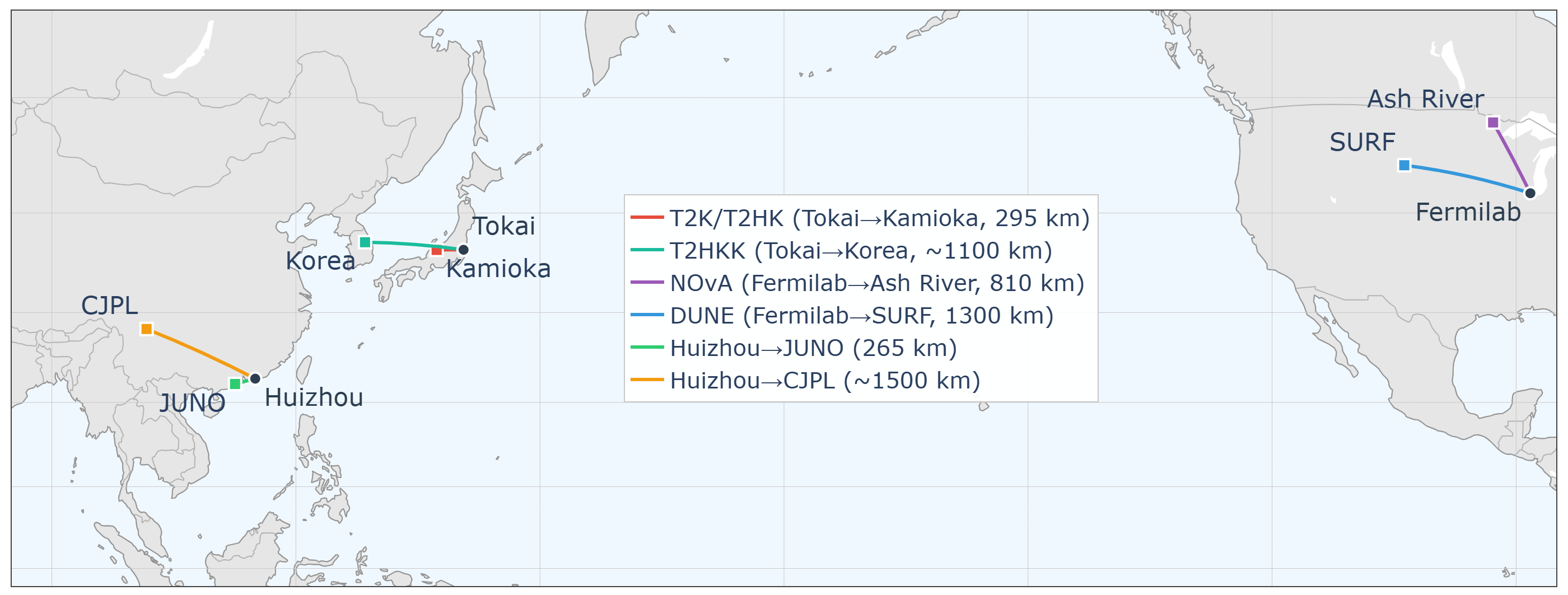}
\caption{Global long-baseline neutrino experimental layouts. The proposed Huizhou–JUNO ($\sim 265$ km) and Huizhou–CJPL ($\sim 1500$ km) baselines are shown together with T2K/T2HK, T2HKK, NOvA and DUNE \cite{DUNE:2016hlj, JUNO:2015zny, Jinping:2016iiq, Hagiwara:2006vn, NOvA:2023iam}. The map highlights the distinct combination of a short baseline with relatively weak matter effects and a long baseline with strong matter effects accessible in southern China.}
\label{fig:baseline_map}
\end{figure}

Figure~\ref{fig:baseline_map} illustrates these two proposed baselines alongside established and planned international long-baseline experiments.

JUNO is a well-characterized neutrino detector, while CJPL provides a deep-underground experimental site capable of hosting dedicated detector instrumentation \cite{JUNO:2015zny, Jinping:2016iiq}. JUNO was originally optimized for reactor-antineutrino physics, including neutrino mass-ordering determination, and CJPL hosts several ongoing underground-physics programs with planned future expansions, including new excavations for neutrino experiments \cite{JNE:2020bwn, PandaX:2024muv, CDEX:2025gtl}. Those existing physics programs are not employed in the present analysis. Within our proposed configuration, the JUNO detector receives the low-energy Huizhou \(\bar{\nu}_\mu\) beam, and a detector deployed at CJPL receives the higher-energy Huizhou \(\nu_\mu\) beam. We rely on the \(\nu_\mu\to\nu_e\) and \(\bar{\nu}_\mu\to\bar{\nu}_e\) appearance spectra measured by these two detector systems to break the parameter compensation and resolve the octant of \(\theta_{23}\).

To overcome the persistent degeneracy near maximal mixing, an attractive strategy is to operate these two accelerator beams in a dual-baseline, dual-energy configuration. Appearance-channel spectra from both paths are used to isolate the octant of \(\theta_{23}\) while marginalizing over the compensating \(\delta_{\rm CP}\). This multi-baseline approach may improve octant discrimination near maximal mixing compared with conventional single-baseline accelerator experiments, though important challenges remain: beam-related systematic uncertainties must be carefully controlled, and detectors would require dedicated upgrades to accommodate the relevant neutrino energy ranges.

This configuration is not intended as a replication of Hyper-Kamiokande and DUNE. Instead, it provides complementary spectral and matter-effect information that can help resolve the \(\theta_{23}\) octant degeneracy precisely in the parameter region where existing long-baseline programs lose sensitivity.

Recent work has explored alternative routes to leptonic CP violation using observables sensitive primarily to \(\cos\delta_{\rm CP}\). One example combines disappearance measurements from JUNO with DUNE or Hyper-Kamiokande \cite{Denton:2023qmd}. An important caveat is the octant degeneracy: even when the true CP phase is CP-conserving, octant confusion may bias the inferred value of $\cos\delta_{\rm CP}$, potentially mimicking CP violation. Existing analyses marginalize over \(\theta_{23}\) within its uncertainty range, yet the false-signal probability under CP-conserving true parameters has not been systematically quantified. Global fits incorporating accelerator data sensitive to \(\sin\delta_{\rm CP}\) can mitigate this issue, but full removal of the degeneracy is never guaranteed. The outcome depends sensitively on the true oscillation parameters, spectral shape, and systematic uncertainties \cite{Nath:2015kjg, Sugama:2023sjf}.

These considerations demonstrate that disappearance-based CP probes, while promising, remain susceptible to spurious signals arising from octant confusion. Robust control of the \(\theta_{23}\)–\(\delta_{\rm CP}\) compensation therefore requires dedicated multi-facility strategies that incorporate appearance-channel information and exploit differing strengths of matter effects. In this paper, we first develop an analytical spectral-decoupling formalism motivated by the quadratic spectral-distance structure of the Poisson Asimov deviance. We then apply this framework to the newly proposed program from Huizhou: one beam directed to the JUNO detector and the other to a detector deployed at CJPL. We quantify how complementary measurements across the configuration break the parameter compensation that underlies the octant degeneracy of \(\theta_{23}\), and examine optimized spectral decoupling strategies to resolve the octant.

\section{Theoretical Framework}
\label{sec:theory_framework}
As theoretical preparation for the baseline comparison between Huizhou--JUNO and Huizhou--CJPL, we develop a spectral geometrical framework to investigate the
$\theta_{23}$--$\delta_{\rm CP}$ degeneracy in three-flavor neutrino oscillations.
Starting from the exact separation of the $\theta_{23}$ and $\delta_{\rm CP}$ dependence of the appearance probability for arbitrary matter density profiles, we introduce a spectral distance defined at the probability level.
This distance is decomposed into an irreducible spectral component and a residual CP-compensation term.
We further clarify the distinction between this purely probability-level geometric description and full statistical estimators such as the Poisson Asimov deviance.
We then establish the connection between our geometric framework and conventional degeneracy analyses relying on discrete probability measurements.
The resulting analytical expressions for the appearance probability in matter, with vacuum as a special limit, provide the foundation for our subsequent comparison of the two baselines.

\subsection{Exact Separation of the $\theta_{23}$ and $\delta_{\rm CP}$ Dependence}
\label{sec:ABCD_decomposition}
To investigate the origin of the $\theta_{23}$--$\delta_{\rm CP}$ degeneracy, we first consider the parameter dependence of the three-flavor appearance probability. Within the standard three-flavor oscillation framework, $\theta_{23}$ and $\delta_{\rm CP}$ can be separated from the propagation dynamics, even for an arbitrary matter density profile \cite{Kimura:2002, Yokomakura:2002}.

In the standard parameterization, the PMNS matrix can be written as
\begin{equation}
U = R_{23}\Gamma_\delta R_{13}\Gamma_\delta^\dagger R_{12},
\end{equation}
where $R_{ij}$ denotes a real rotation in the $(i,j)$ plane and $\Gamma_\delta=\mathrm{diag}(1,1,e^{i\delta_{\rm CP}})$.
Since the standard matter potential commutes with both $R_{23}$ and $\Gamma_\delta$, the flavor-basis Hamiltonian can be factorized as
\begin{equation}
H_f(x)=R_{23}\Gamma_\delta H'(x)\Gamma_\delta^\dagger R_{23}^{T},
\end{equation}
where $H'(x)$ is independent of both $\theta_{23}$ and $\delta_{\rm CP}$. Then the evolution operator satisfies
\begin{equation}
\mathcal{S}(L)=R_{23}\Gamma_\delta \mathcal{S}'(L)\Gamma_\delta^\dagger R_{23}^{T},
\end{equation}
with
\begin{equation}
\mathcal{S}'(L)=\mathcal{T}\exp\left[-i\int_0^L H'(x)\,\mathrm{d}x\right],
\end{equation}
where $\mathcal{T}$ denotes the time-ordering operator, required because $H'(x)$ at different positions does not commute.
For the $\nu_\mu\to\nu_e$ appearance channel, the transition amplitude is therefore given by
\begin{equation}
\mathcal{S}_{e\mu}
=c_{23}\mathcal{S}'_{e2}
+s_{23}e^{-i\delta_{\rm CP}}\mathcal{S}'_{e3},
\end{equation}
where $c_{ij}=\cos\theta_{ij}$ and $s_{ij}=\sin\theta_{ij}$. The appearance probability is in the form of
\begin{align}
P_{\mu e} = c_{23}^2|\mathcal{S}'_{e2}|^2 +s_{23}^2|\mathcal{S}'_{e3}|^2 +
\sin2\theta_{23}\mathrm{Re}\bigl[e^{-i\delta_{\rm CP}}\mathcal{S}_{e2}'^{\ast}\mathcal{S}'_{e3}\bigr].
\label{eq:exact_appearance_decomposition}
\end{align}
The separation in Eq.\,\eqref{eq:exact_appearance_decomposition} is exact and relies on no perturbative or adiabatic approximations; it separates the explicit dependence on $\theta_{23}$ and $\delta_{\rm CP}$ from the energy- and baseline-dependent propagation amplitudes.

In order to make the dependence on $\theta_{23}$ and $\delta_{\rm CP}$ explicit, we therefore define four real coefficients,
\begin{align}
A &= \mathrm{Re}\bigl[\mathcal{S}_{e2}'^{\ast}\mathcal{S}'_{e3}\bigr], \\
B &= \mathrm{Im}\bigl[\mathcal{S}_{e2}'^{\ast}\mathcal{S}'_{e3}\bigr], \\
C &= \tfrac12 \bigl(|\mathcal{S}'_{e2}|^2+|\mathcal{S}'_{e3}|^2\bigr), \\
D &= \tfrac12 \bigl(|\mathcal{S}'_{e2}|^2-|\mathcal{S}'_{e3}|^2\bigr).
\end{align}
These coefficients depend on the neutrino energy $E$, baseline $L$, matter density profile $V$, and the oscillation parameters $\theta_{12}$, $\theta_{13}$, $\Delta m^2_{ij}$, but are independent of $\theta_{23}$ and $\delta_{\rm CP}$. The appearance probability can be written explicitly as
\begin{equation}
P_{\mu e}
= C+D\cos2\theta_{23}
+\sin2\theta_{23}
\left(A\cos\delta_{\rm CP}+B\sin\delta_{\rm CP}\right).
\label{eq:ABCD_decomposition}
\end{equation}
We then further introduce the parameterization
\begin{equation}
\begin{aligned}
u &= \sin2\theta_{23}\cos\delta_{\rm CP}, \\
v &= \sin2\theta_{23}\sin\delta_{\rm CP}, \\
w &= \cos2\theta_{23},
\end{aligned}
\label{eq:spherical_parameterization}
\end{equation}
which satisfies the unit-sphere constraint
\begin{equation}
u^2+v^2+w^2=1.
\end{equation}
In this parameterization, the appearance probability is an affine function of $(u,v,w)$,
\begin{equation}
P_{\mu e}=C+wD+uA+vB.
\label{eq:linear_appearance_probability}
\end{equation}
Under the octant transformation $\theta_{23}\to\pi/2-\theta_{23}$, the parameters transform as
\begin{equation}
(u,v,w)\longrightarrow(u,v,-w).
\end{equation}
Consequently, $D$ is the only coefficient associated with the octant-odd contribution to the appearance probability.

\subsection{Spectral Distance in Probability Space}
\label{sec:spectral_distance}
In neutrino oscillation analyses, the statistical distinguishability between the test and true oscillation parameters can be quantified by the Poisson Asimov deviance.
\begin{equation}
D_{\rm Asimov} = 2\sum_i \left[
\mu_i-\mu_{0,i}
-\mu_{0,i}\ln\left(\frac{\mu_i}{\mu_{0,i}}\right)
\right].
\label{eq:poisson_asimov}
\end{equation}
where $\mu_i$ and $\mu_{0, i}$ denote the expected event counts in the $i$-th energy bin for the test and true oscillation parameters, respectively.
Defining $\Delta\mu_i=\mu_i-\mu_{0,i}$, the Poisson Asimov deviance can be equivalently expressed as
\begin{equation}
D_{\rm Asimov} = \sum_i (\Delta\mu_i)^2
W_i^{\rm integral},
\label{eq:integral_asimov}
\end{equation}
where
\begin{equation}
W_i^{\rm integral}
= 2\int_0^1
\frac{t}{\mu_{0,i}+t\Delta\mu_i}\,\mathrm{d}t.
\end{equation}
This representation reveals the underlying structure of the Poisson Asimov deviance as a weighted squared spectral distance, with weights that depend on the test oscillation parameters. In the limit of small spectral deviations, $W_i^{\rm integral}$ approaches
$1/\mu_{0,i}$, which recovers the usual whitened quadratic approximation.

Motivated by the quadratic spectral-distance structure of the Poisson Asimov deviance, we aim to isolate the spectral properties arising from neutrino oscillations themselves.
Therefore, in the present analytical study, we consider its probability-level geometrical counterpart, defined as the squared Euclidean distance between the test and true oscillation probability spectra,
\begin{equation}
S \equiv |\Delta \boldsymbol{P}|^2
= \sum_i \left[
P_{\mu e}(E_i)-P_{\mu e}^{0}(E_i)
\right]^2.
\label{eq:spectral_distance}
\end{equation}
The choice of an unweighted Euclidean metric, instead of a probability-dependent metric weighted by $1/P_{\mu e}^{0}$, keeps the spectral geometry independent of the true values of $\theta_{23}$ and $\delta_{\rm CP}$ and simplifies the subsequent analytical treatment. In this sense, we adopt the squared-distance structure inspired by the Poisson Asimov deviance, without constructing a direct statistical approximation to the experimental likelihood.

This geometric quantity serves as a proxy for the intrinsic resolving power encoded in the oscillation‑probability spectrum, and is not a full experimental sensitivity estimate. A realistic sensitivity prediction would additionally require neutrino flux, interaction cross sections, detector response, energy resolution, event statistics and systematic uncertainties, all of which are not included in the present probability-level geometric framework.

Recall the decomposition of the appearance probability established in Sec.\,\ref{sec:ABCD_decomposition}. For a discrete energy spectrum, we introduce the spectral vectors
\begin{equation}
\mathbf{f}=(f(E_1),f(E_2),\ldots,f(E_N))^T,
\qquad f\in\{A,B,D\},
\end{equation}
where the non-bold symbols denote the scalar spectral coefficients, rather than the magnitudes of the corresponding spectral vectors. The spectral distance can be expressed as
\begin{equation}
S =
\left|
\Delta w \boldsymbol{D}+
\Delta u \boldsymbol{A}+
\Delta v \boldsymbol{B}
\right|^2,
\label{eq:spectral_distance_ABD}
\end{equation}
where $\Delta w=w-w_0$, $\Delta u=u-u_0$, and $\Delta v=v-v_0$. This expression allows us to discuss the $\theta_{23}$--$\delta_{\rm CP}$ degeneracy in terms of the geometrical relations among the spectral functions $\boldsymbol{D}$, $\boldsymbol{A}$, and $\boldsymbol{B}$.

However, extending the discrete spectral distance to a continuous spectrum requires a choice of integration measure. In the present study, this choice is motivated by two considerations. First, from a theoretical point of view, we expect the spectral geometry to preserve the scaling symmetry of neutrino oscillations in vacuum. Consider two baselines related by $L'=\lambda L$, with their corresponding energy regions related by $\mathcal{E}'=\lambda\mathcal{E}$. Since the vacuum oscillation probability depends on the baseline and energy only through their ratio $L/E$, we have
\begin{equation}
\Delta P(\lambda E;\lambda L)
=
\Delta P(E;L).
\label{eq:vacuum_scaling}
\end{equation}
However, the unnormalized energy integral satisfies
\begin{align}
\int_{\lambda\mathcal{E}}
\bigl[\Delta P(E';\lambda L)\bigr]^2 \mathrm{d}E'
=
\lambda\int_{\mathcal{E}}
\bigl[\Delta P(E;L)\bigr]^2 \mathrm{d}E.
\label{eq:energy_measure_scaling}
\end{align}
The additional factor $\lambda$ arises from the Jacobian of the energy transformation, rather than from any difference in the underlying oscillation probabilities. For a probability-level geometrical description, it is therefore desirable to eliminate such a trivial baseline dependence.

Second, although the present framework isolates the oscillation probability from experiment-specific factors, we still aim to retain a qualitative connection with the behavior of realistic spectral fits. In long-baseline neutrino experiments, the baseline dependence of the event spectrum is governed by several competing effects.
While the geometrical flux dilution introduces an approximate $L^{-2}$ suppression, a longer baseline requires higher neutrino energies to probe the same oscillation phase. The increase in neutrino interaction cross sections and the broader energy coverage of appropriately optimized beams can partially compensate for the geometrical flux loss \cite{Coloma:2012, Diwan:2016}.
Motivated by these two considerations, we adopt spectral inner products that preserve the vacuum scaling symmetry without an additional overall dependence on the baseline length. In particular, we consider the following two choices.
\begin{equation}
\langle \boldsymbol{f},\boldsymbol{g} \rangle_E
\equiv
\frac{1}{|\mathcal{E}|}
\int_{\mathcal{E}} f(E)g(E)\,\mathrm{d}E,
\label{eq:normalized_energy_inner_product}
\end{equation}
The second is defined directly in terms of the oscillation phase,
\begin{equation}
\phi=
\frac{\Delta m_{31}^2L}{4E},
\end{equation}
with the corresponding inner product
\begin{equation}
\langle \boldsymbol{f},\boldsymbol{g} \rangle_\phi
\equiv
\int_{\Phi} f(\phi)g(\phi)\,\mathrm{d}\phi,
\label{eq:phase_inner_product}
\end{equation}
where $\Phi$ denotes the phase region corresponding to the energy region $\mathcal{E}$.
In the subsequent analytical analysis, we primarily adopt the phase-space inner product defined in Eq.\eqref{eq:phase_inner_product} and refer to the selected intervals in oscillation phase as phase windows.

In the continuous limit, we retain the bold notation for elements of the spectral function space, while $f(E)$ or $f(\phi)$ denotes the corresponding point-wise scalar value. The spectral geometry is therefore formulated in the same manner for both discrete and continuous spectra, with the inner product specified accordingly.

\subsection{Geometric Decomposition of the Spectral Distance}
\label{sec:def_R_m}
This decomposition disentangles two distinct physical sources of the $\theta_{23}$--$\delta_{\rm CP}$ degeneracy: an irreducible spectral component carried by the orthogonal projection $\boldsymbol{D}_\perp$, and a residual mismatch that arises from the unit-sphere constraint on the $(u,v,w)$ parameter space.

\begin{figure}[htbp]
\centering
\includegraphics[width=0.5\textwidth]{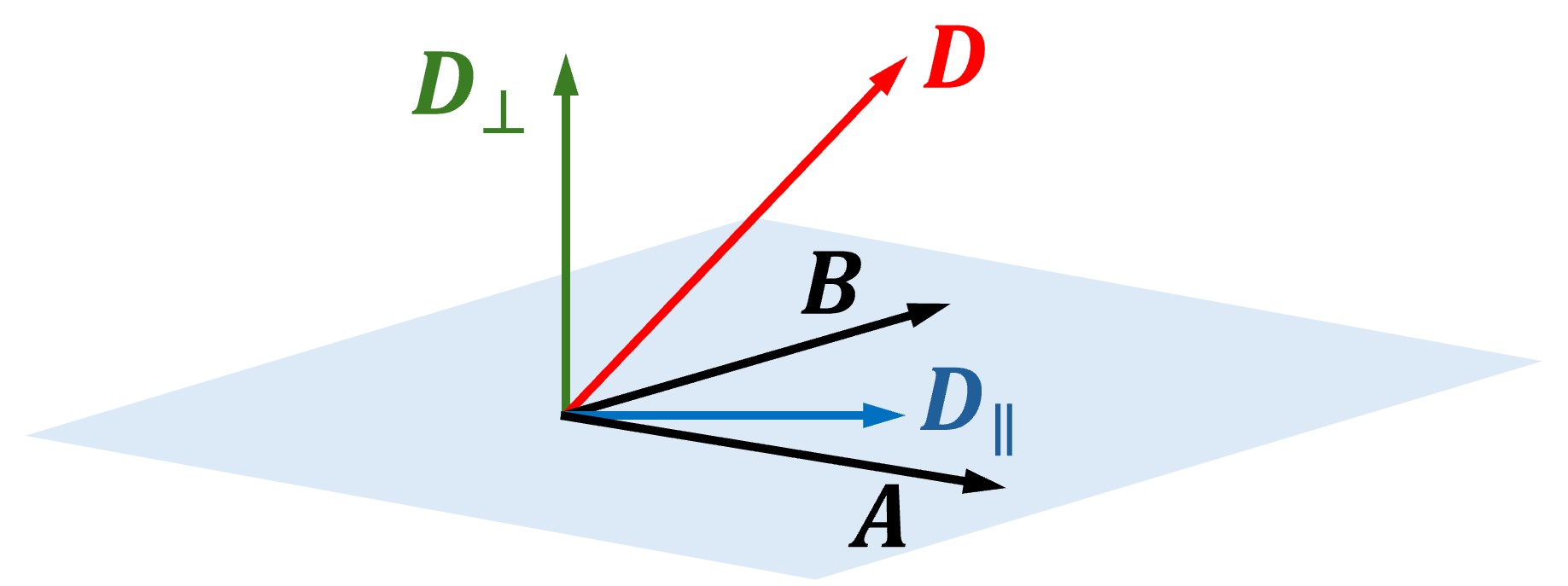}
\caption{Cartoon of the spectral decomposition in the space spanned by $(\boldsymbol{A},\boldsymbol{B},\boldsymbol{D})$.}
\label{fig:spectral_decomp_cartoon}
\end{figure}

The inner products defined in Sec.\,\ref{sec:spectral_distance} are denoted generically by $\langle \boldsymbol{f},\boldsymbol{g} \rangle$, with the associated squared norm $|\boldsymbol{f}|^2=\langle \boldsymbol{f},\boldsymbol{f} \rangle$. We decompose $\boldsymbol{D}$ into components parallel and orthogonal to the subspace spanned by $\boldsymbol{A}$ and $\boldsymbol{B}$,
\begin{equation}
\boldsymbol{D}
= \boldsymbol{D}_\perp
+ \boldsymbol{D}_\parallel,
\label{eq:D_decomp}
\end{equation}
where
\begin{equation}
\boldsymbol{D}_\parallel
= a\boldsymbol{A}+b\boldsymbol{B},
\end{equation}
and the orthogonality conditions
\begin{equation}
\langle \boldsymbol{D}_\perp,\boldsymbol{A} \rangle
=
\langle \boldsymbol{D}_\perp,\boldsymbol{B} \rangle
= 0
\end{equation}
hold. Figure\,\ref{fig:spectral_decomp_cartoon} schematically illustrates the decomposition.

For linearly independent spectral vectors $\boldsymbol{A}$ and $\boldsymbol{B}$, the projection coefficients are determined by
\begin{equation}
\begin{pmatrix}
a & b
\end{pmatrix}^T
=
G^{-1}
\begin{pmatrix}
\langle \boldsymbol{A},\boldsymbol{D} \rangle \\
\langle \boldsymbol{B},\boldsymbol{D} \rangle
\end{pmatrix},
\label{eq:projection_coeff}
\end{equation}
where the Gram matrix reads
\begin{equation}
G =
\begin{pmatrix}
\langle \boldsymbol{A},\boldsymbol{A} \rangle & \langle \boldsymbol{A},\boldsymbol{B} \rangle \\
\langle \boldsymbol{B},\boldsymbol{A} \rangle & \langle \boldsymbol{B},\boldsymbol{B} \rangle
\end{pmatrix}.
\label{eq:gram_matrix}
\end{equation}
If $\boldsymbol{A}$ and $\boldsymbol{B}$ are linearly dependent, the Gram matrix becomes singular, and the orthogonal decomposition must be handled separately.

Substituting Eq.\,\eqref{eq:D_decomp} into Eq.\,\eqref{eq:spectral_distance_ABD} and using orthogonality, we obtain
\begin{align}
S &=
(\Delta w)^2
|\boldsymbol{D}_\perp|^2
\nonumber \\
&+
\left|
(\Delta u+a\Delta w)\boldsymbol{A}
+(\Delta v+b\Delta w)\boldsymbol{B}
\right|^2.
\label{eq:orthogonal_spectral_distance}
\end{align}
We define the spectral residual as
\begin{equation}
R \equiv |\boldsymbol{D}_\perp|^2.
\label{eq:R_def}
\end{equation}
This quantity characterizes the spectral variation associated with $w$ that cannot be compensated by any adjustment of $u$ and $v$.
Since $u$, $v$, and $w$ are subject to the unit‑sphere constraint $u^{2}+v^{2}+w^{2}=1$, the parallel component of the spectral variation may not be fully compensated. To investigate the degeneracy associated with $\theta_{23}$, we define the profiled spectral distance by minimizing $S$ over the compensating CP phase $\delta_{\rm CP}$ at a fixed value of $w$,
\begin{align}
S^{\rm prof}(w)
&\equiv
\min_{\delta_{\rm CP}} S(w,\delta_{\rm CP})
\nonumber \\
&=
(\Delta w)^2 R+m(w),
\label{eq:profiled_decomposition}
\end{align}
where
\begin{align}
m(w)\equiv\min_{\delta_{\rm CP}}
\big|
(\Delta u+a\Delta w)\boldsymbol{A}+(\Delta v+b\Delta w)\boldsymbol{B}
\big|^2.
\label{eq:m_definition}
\end{align}
In the absence of the unit-sphere constraint, the parallel contribution can always be eliminated by choosing $\Delta u=-a\Delta w$ and $\Delta v=-b\Delta w$. However, such a choice may not be physically accessible for a given value of $w$. Therefore, the two terms in Eq.\,\eqref{eq:profiled_decomposition} characterize two distinct mechanisms that prevent complete spectral compensation. While the spectral residual $R$ originates from the component of $\boldsymbol{D}$ orthogonal to the subspace spanned by $\boldsymbol{A}$ and $\boldsymbol{B}$, the mismatch $m(w)$ represents the remaining spectral difference after optimal CP compensation, arising from the geometrical constraint on the oscillation parameters.

To discuss the geometrical properties of the mismatch $m(w)$ further, we introduce the two-dimensional vectors
\begin{equation}
\boldsymbol{y}=
\begin{pmatrix}
u \\ v
\end{pmatrix},
\qquad
\boldsymbol{\gamma}=
\begin{pmatrix}
a \\ b
\end{pmatrix}.
\end{equation}
Using the Gram matrix defined in Eq.\,\eqref{eq:gram_matrix}, the mismatch can be rewritten as
\begin{equation}
m(w)=\min_{\delta_{\rm CP}}
(\Delta \boldsymbol{y}+\Delta w\boldsymbol{\gamma})^T
G
(\Delta \boldsymbol{y}+\Delta w\boldsymbol{\gamma}).
\label{eq:m_quadratic_form}
\end{equation}
Since $G$ is positive definite, the condition for $m(w)=0$ can be calculated as
\begin{equation}
\Delta \boldsymbol{y}
=-\Delta w\boldsymbol{\gamma}.
\end{equation}
Substituting this condition into the unit-sphere constraint, the two zero points of $m(w)$ are given by
\begin{equation}
\Delta w_1=0,
\qquad
\Delta w_2=
\frac{2(a u_0+b v_0-w_0)}{1+a^2+b^2}.
\label{eq:m_zeros}
\end{equation}
Here, the first is the true parameter point, and the second corresponds to its Householder reflection on the unit sphere. The two solutions are distinct unless $a u_0+b v_0=w_0$.

It should be emphasized that the second zero of \(m(w)\) does not necessarily correspond to a second degenerate solution for the profiled spectral distance, since
\begin{equation}
S^{\rm prof}(w_2)=(\Delta w_2)^2R.
\end{equation}
Furthermore, the existence of two distinct zero points reveals an intrinsic limitation of the mismatch \(m(w)\). Since \(m(w)\) is continuous and positive between these two zeros, there exists at least one local maximum in the intervening interval. Consequently, there is a ``sweet spot'' where moving away from the true parameter point can restore CP compensation and reduce the mismatch.
The reduction in \(m(w)\) may compete with the quadratic growth of \((\Delta w)^2 R\), potentially producing an extended region of small spectral distance when R is sufficiently small.

In contrast, the spectral residual $R$ determines a global quadratic lower bound on the profiled spectral distance. Unlike the mismatch $m(w)$, the spectral residual $R$ does not depend on the chosen $\theta_{23}$ and $\delta_{\rm CP}$ parameter point; it depends instead on the energy interval, baseline, matter profile, and the remaining oscillation parameters. These properties make $R$ a more robust quantity for investigating the effects of energy-region selection on parameter degeneracies. In addition, the spectral residual $R$ is an intrinsic property of the spectral space. It can be obtained directly from an unconstrained linear least-squares problem without imposing the unit-sphere constraint on the oscillation parameters. It directly characterizes the identifiability of $w$ in an unconstrained SVD-based analysis of the design matrix $X=(\boldsymbol{A},\boldsymbol{B},\boldsymbol{D})$.

\subsection{Geometric Limitations of Discrete Energy-Point Analyses}
\label{sec:geo_limit}
As the geometrical roles of the spectral residual $R$ and the mismatch $m(w)$ are established, we can consider the limitation when the oscillation probabilities are evaluated at only one or two discrete energy points.
A common choice in discrete energy-point analyses is to combine the neutrino and antineutrino appearance probabilities, namely $P_{\mu e}$ and $P_{\bar{\mu}\bar{e}}$, at a given energy. In this case, the spectral vectors $\boldsymbol{A}$,
$\boldsymbol{B}$, and $\boldsymbol{D}$ are two-dimensional,
\begin{equation}
\boldsymbol{A}=
\begin{pmatrix}
A_\nu \\
A_{\bar{\nu}}
\end{pmatrix},
\quad
\boldsymbol{B}=
\begin{pmatrix}
B_\nu \\
B_{\bar{\nu}}
\end{pmatrix},
\quad
\boldsymbol{D}=
\begin{pmatrix}
D_\nu \\
D_{\bar{\nu}}
\end{pmatrix},
\qquad
\boldsymbol{A},\boldsymbol{B},\boldsymbol{D}
\in\mathbb{R}^2.
\end{equation}
For a generic choice of the neutrino energy, the spectral vectors $\boldsymbol{A}$ and $\boldsymbol{B}$ normally are linearly independent and therefore span the entire two-dimensional spectral space,
\begin{equation}
\mathrm{span}\{\boldsymbol{A},\boldsymbol{B}\}
=\mathbb{R}^2.
\end{equation}
Consequently, the spectral residual $R=0$. The profiled spectral distance therefore reduces to
\begin{equation}
S_{\rm prof}(w)=m(w).
\end{equation}
Applying the degeneracy condition, $\boldsymbol P=\boldsymbol P^0$, is equivalent to finding the zeros of $m(w)$, while treating the fake solution as the Householder reflection. Therefore, scanning over discrete energy points essentially traces the evolution of the Householder reflection as a function of energy.
However, the spectral geometry becomes fundamentally different when considering continuous energy spectra, particularly when combining energy regions around multiple oscillation maxima. The spectral residual $R$ is no longer necessarily zero, and the Householder-reflected point does not necessarily correspond to a minimum of the profiled spectral distance. Even pronounced or irregular variations in the reflected solution's location across different energy points do not, by themselves, indicate how effectively the combined spectrum distinguishes different values of $\theta_{23}$. Instead, the irreducible spectral contribution is governed by the combined spectrum's residual $R$.

The same argument applies when combining two distinct energy points within a single appearance channel, provided that $\boldsymbol{A}$ and $\boldsymbol{B}$ are linearly independent. In that case one again obtains $R=0$ and degeneracy governed by the parameter-space constraint.

The spectral residual $R$ and mismatch $m(w)$ derived above provide the necessary tools to study the $\theta_{23}$--$\delta_{\rm CP}$ degeneracy through complementary spectral responses. In this analytical study, we focus primarily on the spectral residual $R$, seeking to enhance it by appropriately selecting and combining energy regions. Since $R$ provides a global quadratic lower bound on the profiled spectral distance, this strategy reduces our reliance on the potentially complicated behavior of $m(w)$. Based on this strategy, we investigate how the choice of baseline and energy region can enhance spectral complementarity, with particular attention to the two proposed baselines: Huizhou--JUNO and Huizhou--CJPL.

\section{Spectral Geometry of $\theta_{23}$ Degeneracy and Energy-Region Complementarity}
\label{sec:spectral}

With the geometric framework for the $\theta_{23}$--$\delta_{\rm CP}$ degeneracy now in hand, we turn to the analytical properties that govern the magnitude of $R$. To this end, we employ analytical approximations for the three‑flavor appearance probability in vacuum and in matter to explore the functional relations among the spectral coefficients $A$, $B$, and $D$.

In particular, we examine how the widths and relative locations of the phase windows corresponding to the selected energy regions affect the spectral residual, emphasizing the complementarity between energy regions around different oscillation maxima. We further investigate how matter effects and combining different baselines modify this spectral complementarity.

Throughout this section, unless otherwise specified, the $n$th oscillation maximum refers to the vacuum oscillation phase defined by
\begin{equation}
    \Delta \equiv \frac{\Delta m_{31}^2 L}{4E}
    = \frac{(2n-1)\pi}{2},
    \qquad n=1,2,\ldots.
\end{equation}
This convention is used consistently in both vacuum and matter, irrespective of the matter-induced shifts in the actual probability maxima.

Unless otherwise specified, all numerical calculations in this work adopt the NuFIT 6.0 best-fit values for $\theta_{12}$, $\theta_{13}$, $\Delta m_{21}^2$, and $\Delta m_{31}^2$ for normal mass ordering, including the Super-Kamiokande and IceCube atmospheric neutrino data~\cite{Esteban:2024}.

\subsection{Analytical Appearance Probabilities and the Common Phase Offset}
Following the discussion in Sec.~\ref{sec:geo_limit}, we have concluded that the spectral residual $R$ vanishes for a generic combination of two energy points. However, special configurations can arise when the two CP-dependent spectral vectors become linearly dependent:
\begin{equation}
    \frac{A(E_1)}{B(E_1)}
    =
    \frac{A(E_2)}{B(E_2)}.
    \label{eq:AB_collinearity}
\end{equation}
Under this condition, the spectral residual $R$ is nonzero if
\begin{equation}
    \frac{D(E_1)}{B(E_1)}
    \neq
    \frac{D(E_2)}{B(E_2)}.
    \label{eq:BD_non_collinearity}
\end{equation}
A natural question is therefore whether the analytical structure of the three-flavor appearance probability admits such configurations. 

To address this question, we first adopt the$\sqrt{\epsilon}$ perturbation theory
developed by Asano and Minakata~\cite{Asano:2011}, in which $\epsilon\equiv\Delta m_{21}^2/\Delta m_{31}^2$ and $s_{13}^2$ is counted as $\mathcal{O}(\epsilon)$, we retain terms up to $\mathcal{O}(\epsilon^2)$ in the appearance probability.
Defining the oscillation phases as
\begin{equation}
    \Delta_{ij}\equiv\frac{\Delta m_{ij}^2L}{4E},
    \qquad \Delta\equiv\Delta_{31},
\end{equation}
we have $\Delta_{21}=\epsilon\Delta$ and $\Delta_{32}=(1-\epsilon)\Delta$, with
$\Delta_{31}\simeq\Delta_{32}$ at leading order.
Rearranging their expressions according to Eq.~\eqref{eq:ABCD_decomposition}, we obtain the spectral coefficients $A$, $B$, and $D$ in constant-density matter as follows:
\begin{align}
    A_{\rm AM}^{\rm MSW} &=
    2s_{13}^2\sigma\Delta^2
    \operatorname{sinc}(\Delta-\beta)\cos\Delta,
    \label{eq:A_AM}\\
    B_{\rm AM}^{\rm MSW} &=
    -2s_{13}^2\sigma\Delta^2
    \operatorname{sinc}(\Delta-\beta)\sin\Delta,
    \label{eq:B_AM}\\
    D_{\rm AM}^{\rm MSW} &=
    -2s_{13}^2\Delta^2
    \operatorname{sinc}^2(\Delta-\beta)(1+\Xi),
    \label{eq:D_AM}
\end{align}
where the lower index AM denotes Asano-Minakata, and
\begin{equation}
    \sigma_0=\frac{2\epsilon s_{12}c_{12}}{s_{13}},
    \qquad
    \sigma=\sigma_0\operatorname{sinc}\beta,
    \qquad
    \beta=\frac{VL}{2}.
    \label{eq:sigma_definition}
\end{equation}
with $V=\sqrt{2}G_FN_e$ being the matter potential and $\operatorname{sinc}(x)\equiv\sin(x)/x$,
and
\begin{align}
    \Xi={}&-s_{13}^2
    \nonumber\\
    &+4s_{13}^2\frac{\beta\Delta}{\Delta-\beta}
    \left(
        \cot(\Delta-\beta)-\frac{1}{\Delta-\beta}
    \right)
    \nonumber\\
    &-2\epsilon s_{12}^2
    \left[
        1+\Delta\left(
            \cot(\Delta-\beta)-\frac{1}{\Delta-\beta}
        \right)
    \right]
    \nonumber\\
    &-\frac{\sigma^2(\Delta-\beta)^2}
    {4\sin^2(\Delta-\beta)}.
\end{align}
Higher‑order corrections to the leading‑atmospheric contribution to $D$ are contained in $\Xi$.

It is worth emphasizing that, despite the inclusion of matter effects and higher-order corrections up to $\mathcal{O}(\epsilon^2)$, the ratio of the two CP-dependent spectral coefficients retains the simple form
\begin{equation}
    \frac{A_{\rm AM}}{B_{\rm AM}}=-\cot\Delta.
    \label{eq:AB_ratio}
\end{equation}
This relation is independent of the matter potential within the adopted perturbative truncation and serves as the basis for our subsequent discussion of energy-region complementarity. In the vacuum limit ($\beta\to0$), $\sigma$ reduces to $\sigma_0$, while the ratio $A/B$ remains unchanged. The same relation also holds in the conventional Cervera approximation~\cite{Cervera:2000}, since the higher-order corrections included in the Asano–Minakata approximation do not modify the CP-dependent interference term at $\mathcal{O}(\epsilon^2)$.
In contrast, the spectral coefficient $D$ receives higher-order corrections encoded in $\Xi$. To obtain compact analytical expressions in the subsequent discussion, we will also consider the dominant atmospheric contribution to $D$, following the spirit of the simplified probability analysis in Ref.~\cite{Minakata:2013},
\begin{equation}
    D_{\rm atm}^{\rm MSW}
    =-2c_{13}^2s_{13}^2\Delta^2
    \operatorname{sinc}^2(\Delta-\beta).
    \label{eq:D_atm}
\end{equation}

A particular realization of the geometrical condition in Eq.\eqref{eq:AB_collinearity} can be found in the analysis of Minakata and Parke~\cite{Minakata:2013}, where the neutrino and antineutrino appearance probabilities at the first vacuum oscillation maximum are combined to determine $\theta_{23}$ independently of the CP phase within their adopted approximation. In this geometrical framework, this corresponds to a nonzero spectral residual $R$ arising from reducing the CP-compensation subspace to one dimension.

\begin{figure}[htbp]
    \centering
    \includegraphics[width=0.95\textwidth]
    {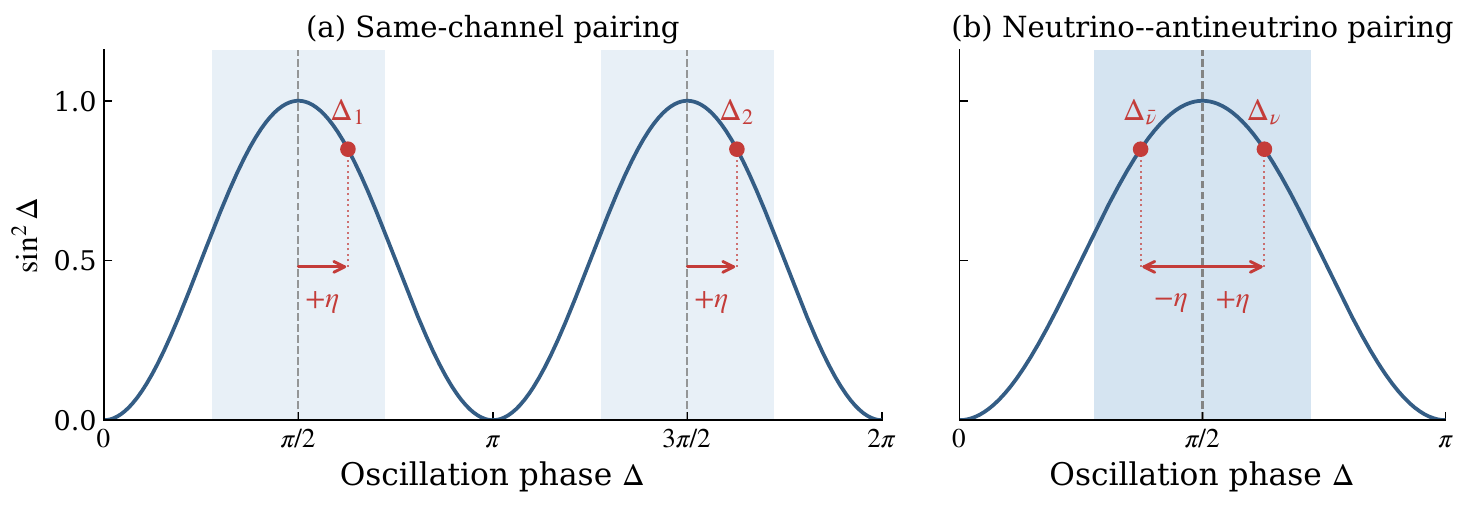}
    \caption{Schematic illustration of common-phase-offset
    pairings using the vacuum atmospheric oscillation factor
    $\sin^2\Delta$.
    (a) Same-channel pairing with identical phase offsets
    from distinct oscillation maxima.
    (b) Neutrino--antineutrino pairing with opposite phase
    offsets from the respective oscillation maxima.
    The shaded regions represent phase windows with a
    common half-width $H$, and the red markers indicate
    representative paired phase points.}
    \label{fig:phase_pairing}
\end{figure}

We further observe that the pairing at vacuum oscillation maxima is a special case of a more general class of energy-point configurations satisfying Eq.~\eqref{eq:AB_collinearity}.
For the combination of neutrino and antineutrino
appearance channels, such configurations can be
constructed by introducing opposite phase offsets
from the respective vacuum oscillation maxima,
\begin{equation}
    \Delta_\nu =
    \left(n+\frac{1}{2}\right)\pi+\eta,
    \qquad
    \Delta_{\bar{\nu}} =
    \left(m+\frac{1}{2}\right)\pi-\eta.
    \label{eq:nu_anti_nu_pairing_condition}
\end{equation}
For two distinct energy points within the same neutrino appearance channel, the corresponding condition is instead realized by introducing an identical phase offset from two distinct vacuum oscillation maxima,
\begin{equation}
    \Delta_1 =
    \left(n+\frac{1}{2}\right)\pi+\eta,
    \qquad
    \Delta_2 =
    \left(m+\frac{1}{2}\right)\pi+\eta,
    \qquad n\neq m.
\end{equation}
Throughout the following discussion, we restrict the phase windows to the regions between adjacent vacuum oscillation nodes, $\eta \in [-H, H]$, so the common phase half-width satisfies $0\leq H\leq\pi/2$. The two types of common-phase-offset pairings are schematically illustrated in Fig.~\ref{fig:phase_pairing}.

In both cases, the ratio $A/B$ at the two paired energy points satisfies
\begin{equation}
    \left.\frac{A}{B}\right|_1
    =
    \left.\frac{A}{B}\right|_2
    =\tan\eta.
    \label{eq:common_phase_offset}
\end{equation}
Common-phase-offset pairings denote two phase windows for which the CP-dependent coefficient ratio $A/B$ is identical point-by-point under the prescribed phase-offset correspondence.
We refer to these configurations as \emph{common-phase-offset pairings}, with the pairing at oscillation maxima recovered in the special case $\eta=0$.

As demonstrated in \ref{app:narrow_windows}, the continuous spectrum provides additional information through the derivatives of the spectral coefficients.
Under the dominant atmospheric approximation in vacuum, the spectral residual scales as
$\mathcal{O}(H^5)$ for a single narrow window and $\mathcal{O}(H^3)$ for two generic narrow windows, where $H$ denotes the phase half-width.

In both cases, the nonvanishing residual arises from higher-order terms in the narrow-window expansion. In contrast, for two windows with a common phase offset, the residual can already arise at zeroth order, through the same geometric mechanism identified in the two-point analysis.

\subsection{Finite-Width Common Phase Offset Pairings in Vacuum}
\label{sec:pairing_vac}
As demonstrated in \ref{app:narrow_windows}, for a single narrow window, the minimization over the projection coefficients $a$ and $b$ allows the zeroth- and first-order terms in the spectral expansion to be compensated at leading order, as shown in Eqs.\eqref{eq:single_narrow_window_a}~\eqref{eq:single_narrow_window_b}. For two generic narrow windows, the two projection coefficients are instead required to simultaneously compensate the zeroth-order terms at both window centers, as shown in Eq.\eqref{eq:double_narrow_window_b}. In contrast, for common phase offset pairings satisfying Eqs.\eqref{eq:AB_collinearity}~\eqref{eq:BD_non_collinearity}, even the zeroth-order terms cannot be simultaneously compensated. A nonvanishing residual therefore arises already at zeroth order, without relying on the derivatives of the spectral coefficients.

Motivated by this observation, we first consider the spectral residual of two energy points with a common phase offset $\eta$. According to the definition of the spectral residual in Sec.\ref{sec:def_R_m}, we have
\begin{align}
    R_{\rm pair}(\eta)
    &= \min_{a,b}\sum_{i=1}^{2}
    (D_i-aA_i-bB_i)^2 \nonumber\\
    &= \min_{a,b}\sum_{i=1}^{2}
    [D_i-B_i(a\tan\eta+b)]^2,
\end{align}
where the subscript $i$ labels the two paired energy points, and the dependence of the spectral coefficients $A_i, B_i, D_i$ on $\eta$ is left implicit. By setting $z=a\tan\eta+b$, the minimization over the two projection coefficients reduces to a one-dimensional minimization,
\begin{equation}
    R_{\rm pair}(\eta)
    =\min_z\sum_{i=1}^{2}(D_i-zB_i)^2.
\end{equation}
The minimum is attained at
\begin{equation}
    z_{\rm min}
    =\frac{D_1B_1+D_2B_2}{B_1^2+B_2^2},
\end{equation}
which gives the residual
\begin{equation}
    R_{\rm pair}(\eta)
    =\frac{B_1^2B_2^2}{B_1^2+B_2^2}
    \left(\frac{D_1}{B_1}-\frac{D_2}{B_2}\right)^2,
    \label{eq:pair_residual_ratio}
\end{equation}
for non-vanishing $B_1$ and $B_2$. Therefore, once the common phase offset condition is satisfied, the spectral residual is governed by the difference between the $D/B$ ratios at the two paired energy points, along with the corresponding spectral amplitudes. It therefore provides a quantitative measure of the spectral complementarity between different energy points in suppressing CP compensation.
\begin{figure}[htbp]
    \centering
    \includegraphics[width=0.7\linewidth]
    {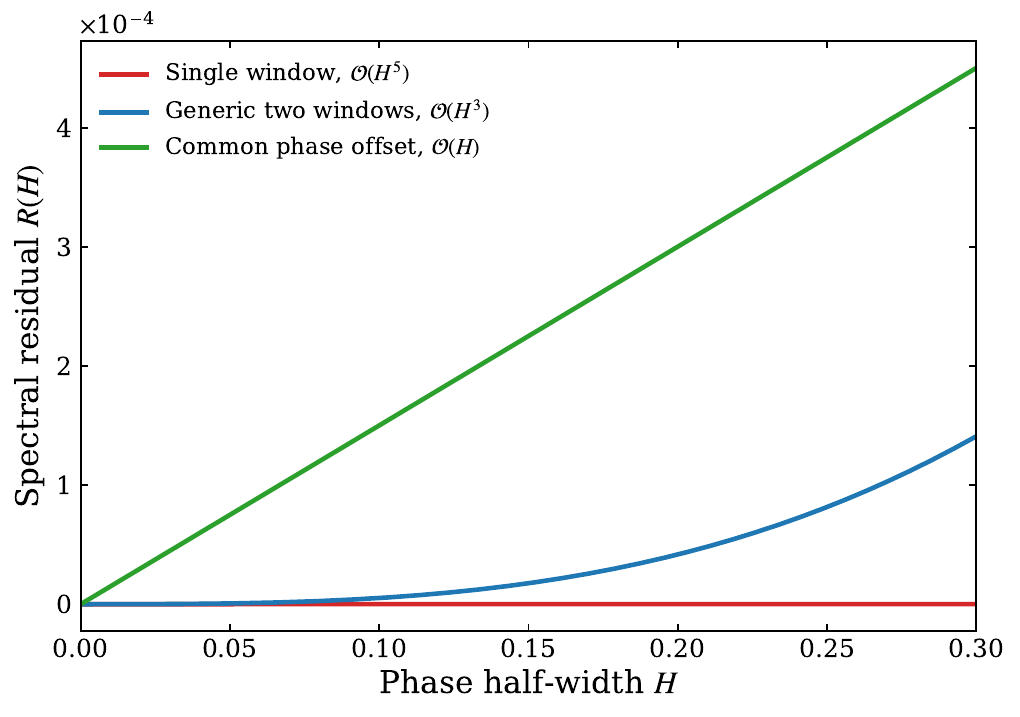}
    \caption{Leading‑order spectral residuals for three representative vacuum window configurations under the dominant atmospheric approximation. The single‑window and generic two‑window results are obtained from Eqs.~\eqref{eq:single_window_scaling} and~\eqref{eq:two_window_scaling}, respectively, while the common‑phase‑offset pairing is evaluated using $2H\,R_{\rm pair}(0)$ from Eq.~\eqref{eq:pair_residual_ratio}. The three configurations exhibit distinct asymptotic behaviors, $R\propto H^5$, $H^3$, and $H$, respectively. Note that vanishing spectral residual holds for generic two‑point combinations; non‑zero residual can appear for special collinear common‑phase‑offset configurations.}
    \label{fig:narrow_window_scaling}
\end{figure}

For sufficiently narrow windows, higher‑order corrections break the exact collinearity condition for common‑phase‑offset pairings. The phase‑corrected pairing prescription derived in~\ref{app:phase_correction} mitigates this collinearity‑breaking effect for small‑$H$ windows.

\subsubsection{Pairing of Different Oscillation Maxima}
We first consider the combination of the first and second vacuum oscillation maxima in the neutrino appearance channel. 

Taking the vacuum limit of Eqs.~\eqref{eq:A_AM}--\eqref{eq:D_AM}, namely $\beta=0$ and $\sigma=\sigma_0$, the spectral coefficients reduce to
\begin{align}
    A_{\rm AM}^{\rm vac}
    &=2s_{13}^2\sigma_0\Delta\sin\Delta\cos\Delta,\\
    B_{\rm AM}^{\rm vac}
    &=-2s_{13}^2\sigma_0\Delta\sin^2\Delta,\\
    D_{\rm AM}^{\rm vac}
    &=-2s_{13}^2\sin^2\Delta(1+\Xi_{\rm vac}),
\end{align}
where
\begin{equation}
    \Xi_{\rm vac}
    =-s_{13}^2
    -2\epsilon s_{12}^2\Delta\cot\Delta
    -\frac{\sigma_0^2\Delta^2}{4\sin^2\Delta}.
\end{equation}
Following the common phase offset condition, the oscillation phases of the two paired energy points are given by
\begin{equation}
    \Delta_1=\frac{\pi}{2}+\eta,\qquad
    \Delta_2=\frac{3\pi}{2}+\eta.
\end{equation}
For the two paired energy points, we have $\sin^2\Delta_i=\cos^2\eta$ and $\cot\Delta_i=-\tan\eta$, such that
\begin{equation}
    \frac{D_i}{B_i}
    =\frac{c_{13}^2}{\sigma_0\Delta_i}
    +\frac{2\epsilon s_{12}^2}{\sigma_0}\tan\eta
    -\frac{\sigma_0\Delta_i}{4\cos^2\eta}.
    \label{eq:DB_ratio_AM_vac}
\end{equation}
Consequently, the difference between the ratios $D/B$ at the two paired energy points is given by
\begin{equation}
    \frac{D_1}{B_1}-\frac{D_2}{B_2}
    =
    \frac{\Delta_2-\Delta_1}
    {\sigma_0\Delta_1\Delta_2}
    \left(
        c_{13}^2+
        \frac{\sigma_0^2\Delta_1\Delta_2}{4\cos^2\eta}
    \right).
\end{equation}
Substituting these relations into Eq.~\eqref{eq:pair_residual_ratio}, we obtain
\begin{equation}
    R_{\rm pair,AM}^{\rm vac}(\eta)
    =
    4s_{13}^4
    \frac{(\Delta_2-\Delta_1)^2}
    {\Delta_1^2+\Delta_2^2}
    \left(
        c_{13}^2\cos^2\eta+
        \frac{\sigma_0^2}{4}\Delta_1\Delta_2
    \right)^2.
    \label{eq:R_pair_AM_vac}
\end{equation}
 Here, if the two paired energy points are taken as the centers of two narrow windows, the non-vanishing zeroth-order residual leads to an $\mathcal O(H)$ contribution to the spectral residual of the combined windows. To extend the pointwise pairing to finite-width phase windows, we consider two phase windows with a common half-width $H$ around the respective oscillation maxima. Each window can be subdivided into $N$ narrower windows with a phase half-width $h=H/N$.
The spectral residual of the combined windows is bounded from below by the sum of the independently minimized residuals of the paired subwindows:
\begin{equation}
    R_{\rm full}\geq\sum_{j=1}^{N}R_j.
\end{equation}
For generic narrow-window pairings, the residual arises from the mismatch of the first-order terms. Consequently, provided that the pairings remain nondegenerate, the accumulated residual scales as
\begin{equation}
    \sum_{j=1}^{N}R_j
    =\mathcal O(Nh^3)
    =\mathcal O\left(\frac{H^3}{N^2}\right),
\end{equation}
which vanishes in the limit of infinitely fine subdivision at fixed $H$. In contrast, common phase offset pairings retain a nonvanishing zeroth-order residual. The accumulated residual instead scales as
\begin{equation}
    \sum_{j=1}^{N}R_j
    =\mathcal O(Nh)=\mathcal O(H),
\end{equation}
allowing a finite residual contribution to be retained in the continuous limit. Figure~\ref{fig:narrow_window_scaling} illustrates the distinct leading-order behaviors of the spectral residual for these three window configurations. The linear dependence on $H$ for common phase offset pairing avoids the strong higher-order suppression associated with single-window and generic two-window configurations.

Motivated by this observation, we construct a lower bound on the full spectral residual by integrating the pointwise pairing residual over the common phase offset,
\begin{align}
R_{\rm AM}^{\rm vac}(H)
&=\min_{a,b}\int_{-H}^{H}
\sum_{i=1}^{2}
(D_i-aA_i-bB_i)^2\,{\rm d}\eta
\nonumber\\
&\geq
\int_{-H}^{H}\min_{a,b}
\sum_{i=1}^{2}
(D_i-aA_i-bB_i)^2\,{\rm d}\eta
\nonumber\\
&=\int_{-H}^{H}
R_{\rm pair,AM}^{\rm vac}(\eta)\,{\rm d}\eta
\equiv R_{\rm int,AM}^{\rm vac}(H).
\end{align}
Using Eq.~\eqref{eq:R_pair_AM_vac}, we obtain
\begin{equation}
\begin{aligned}
R_{\rm int,AM}^{\rm vac}(H)
={}&4c_{13}^4s_{13}^4(\Delta_2-\Delta_1)^2
\int_{-H}^{H}
\frac{\cos^4\eta}
{\Delta_1^2+\Delta_2^2}\\
&\times
\left(
1+\frac{\sigma_0^2\Delta_1\Delta_2}
{4c_{13}^2\cos^2\eta}
\right)^2 {\rm d}\eta.
\end{aligned}
\label{eq:R_int_AM_vac}
\end{equation}
Retaining only the dominant atmospheric contribution to D, as given in Eq.\eqref{eq:D_atm}, the integrated pairing residual reduces to
\begin{equation}
\begin{aligned}
R_{\rm int,atm}^{\rm vac}(H)
={}&4c_{13}^4s_{13}^4\left(\Delta_2-\Delta_1\right)^2
\int_{-H}^{H}
\frac{\cos^4\eta}
{\Delta_1^2+\Delta_2^2}{\rm d}\eta.
\end{aligned}
\label{eq:R_int_atm_vac}
\end{equation}

As shown in Table\ref{tab:vac_pairing_validation}, the integrated pairing residual captures more than \(99\%\) of the full spectral residual within the Asano–Minakata approximation across the considered window-width range. This shows that the dominant contribution to the spectral residual comes from the pointwise complementarity between the paired phase windows, despite relaxing the global minimization constraint. Furthermore, retaining the solar contribution to D significantly improves the agreement with the exact three-flavor results: for \(0.2\leq H\leq 1.0\), the integrated Asano–Minakata residual reproduces the exact spectral residual within approximately \(2.4\%\).

For sufficiently narrow windows, however, a noticeable discrepancy emerges between the Asano–Minakata approximation and exact three-flavor results, despite the excellent agreement between \(R_{\rm int,AM}^{\rm vac}\) and \(R_{\rm AM}^{\rm vac}\). This discrepancy arises from higher-order corrections to the CP-dependent spectral directions \(A,B\), which break the exact collinearity assumed in the common-phase-offset condition. Although these corrections are small, their effect on the spectral residual becomes significant in the narrow-window limit.

\begin{table}[htbp]
\centering
\caption{
Comparison of the analytical integrated pairing residuals with the full spectral residuals obtained numerically from the Asano–Minakata approximation and the exact three-flavor vacuum oscillation probability. 
The numerical calculations use the NuFIT 6.0 best-fit results for normal mass ordering,including the Super-Kamiokande and IceCube atmospheric neutrino data~\cite{Esteban:2024}.
Specifically,
\(\sin^2\theta_{12} = 0.308\),\(\sin^2\theta_{13} = 0.02215\), 
\(\Delta m_{21}^2 = 7.49\times10^{-5}\,\mathrm{eV}^2\), 
\(\Delta m_{31}^2 = 2.5129\times10^{-3}\,\mathrm{eV}^2\).
All ratios are expressed as percentages.
}
\label{tab:vac_pairing_validation}
\begin{tabular}{c|cc|cc}
\hline\hline
& \multicolumn{2}{c|}{$R/R_{\rm AM}^{\rm vac}$ (\%)}
& \multicolumn{2}{c}{$R/R_{\rm exact}^{\rm vac}$ (\%)}\\
$H$
& $R_{\rm int,atm}^{\rm vac}$
& $R_{\rm int,AM}^{\rm vac}$
& $R_{\rm int,atm}^{\rm vac}$
& $R_{\rm int,AM}^{\rm vac}$\\
\hline
0.05 & 88.21 & 100.0000 & 128.71 & 145.92\\
0.10 & 88.19 &  99.9999 &  97.61 & 110.69\\
0.20 & 88.11 &  99.9990 &  89.75 & 101.87\\
0.30 & 87.98 &  99.9950 &  88.16 & 100.20\\
0.40 & 87.79 &  99.9834 &  87.44 &  99.58\\
0.60 & 87.25 &  99.9047 &  86.45 &  98.99\\
0.80 & 86.45 &  99.6531 &  85.43 &  98.47\\
1.00 & 85.34 &  99.0422 &  84.17 &  97.69\\
\hline\hline
\end{tabular}
\end{table}

We emphasize that \(R_{\rm int}\) constitutes a mathematical lower bound for the full spectral residual. Within the Asano–Minakata approximation and over the considered window-width range, it numerically accounts for more than \(99\%\) of the full spectral residual.

Nevertheless, for the relatively broad phase windows of primary interest in this work, the original expression in Eq.~\eqref{eq:R_int_AM_vac} already provides a sufficiently accurate approximation. We therefore retain its original form in the subsequent analytical discussions. A minimal correction to the pairing condition is developed in \ref{app:phase_correction}. As demonstrated in Table~\ref{tab:vac_phase_correction}, the phase-corrected integral provides an excellent approximation to the exact three-flavor spectral residual, with a relative deviation below $1\%$ for all the tested
window widths within $0.001\leq H\leq 1.0$. Even under the dominant atmospheric approximation, the corrected integral retains more than $85\%$ of the exact spectral residual over the same set of window widths.

\subsubsection{Pairing of Neutrino and Antineutrino at Maxima}
We now consider pairing neutrinos and antineutrinos in the appearance channels in vacuum. Under the common phase offset condition, the pointwise spectral residual is again given by Eq.~\eqref{eq:pair_residual_ratio}. In this case, however, the CP conjugation changes the sign of $B$ while leaving $A$ and $D$ unchanged.

Unlike pairing within the same appearance channel, for the common phase-offset condition of the neutrino and antineutrino in Eq.~\eqref{eq:nu_anti_nu_pairing_condition}, $n$ and $m$ need not differ. While the ratio $D_\nu/B_\nu$ retains the form of Eq.\eqref{eq:DB_ratio_AM_vac}, the corresponding ratio for the antineutrino channel becomes
\begin{equation}
    \frac{D_{\bar{\nu}}}{B_{\bar{\nu}}}
    =
    -\frac{c_{13}^2}{\sigma_0\Delta_{\bar{\nu}}}
    +\frac{2\epsilon s_{12}^2}{\sigma_0}\tan\eta
    +\frac{\sigma_0\Delta_{\bar{\nu}}}{4\cos^2\eta}.
\end{equation}
As a result, the difference between the two ratios is given by
\begin{equation}
    \frac{D_\nu}{B_\nu}
    -\frac{D_{\bar{\nu}}}{B_{\bar{\nu}}}
    =
    \frac{\Delta_\nu+\Delta_{\bar{\nu}}}
    {\sigma_0\Delta_\nu\Delta_{\bar{\nu}}}
    \left(
        c_{13}^2
        -\frac{\sigma_0^2
        \Delta_\nu\Delta_{\bar{\nu}}}
        {4\cos^2\eta}
    \right).
\end{equation}
Substituting these relations into Eq.~\eqref{eq:pair_residual_ratio}, we obtain
\begin{equation}
    \begin{aligned}
    R_{\rm pair,AM}^{\rm vac,\nu\bar{\nu}}(\eta)
    ={}&
    4s_{13}^4
    \frac{(\Delta_\nu+\Delta_{\bar{\nu}})^2}
    {\Delta_\nu^2+\Delta_{\bar{\nu}}^2}
    \left(
        c_{13}^2\cos^2\eta
        -\frac{\sigma_0^2}{4}
        \Delta_\nu\Delta_{\bar{\nu}}
    \right)^2.
    \end{aligned}
    \label{eq:R_pair_AM_vac_nunubar}
\end{equation}
Following the same procedure as in the previous subsection, we integrate the point-wise pairing residual over the common phase offset,
\begin{equation}
    \begin{aligned}
    R_{\rm int,AM}^{\rm vac,\nu\bar{\nu}}(H)
    ={}&
    4c_{13}^4s_{13}^4
    (\Delta_\nu+\Delta_{\bar{\nu}})^2
    \int_{-H}^{H}
    \frac{\cos^4\eta}
    {\Delta_\nu^2+\Delta_{\bar{\nu}}^2}\\
    &\times
    \left(
        1-\frac{\sigma_0^2
        \Delta_\nu\Delta_{\bar{\nu}}}
        {4c_{13}^2\cos^2\eta}
    \right)^2 {\rm d}\eta.
    \end{aligned}
    \label{eq:R_int_AM_vac_nunubar}
\end{equation}

Retaining only the dominant atmospheric contribution to $D$, the integrated pairing residual reduces to
\begin{equation}
    \begin{aligned}
    R_{\rm int,atm}^{\rm vac,\nu\bar{\nu}}(H)
    ={}&
    4c_{13}^4s_{13}^4
    (\Delta_\nu+\Delta_{\bar{\nu}})^2
    \int_{-H}^{H}
    \frac{\cos^4\eta}
    {\Delta_\nu^2+\Delta_{\bar{\nu}}^2}\,{\rm d}\eta.
    \end{aligned}
    \label{eq:R_int_atm_vac_nunubar}
\end{equation}
In the following discussion, we focus primarily on the pairing of neutrino and antineutrino appearance channels around the first oscillation maximum, where the solar
contribution to $D$ remains relatively small. The dominant atmospheric approximation, therefore, provides a sufficiently accurate description of the spectral residual
for the phase windows of interest. Furthermore, the phase correction developed in
\ref{app:phase_correction} also applies to the neutrino–antineutrino pairing, substantially improving accuracy in the narrow-window regime.

\subsubsection{Comparison of Vacuum Pairing Strategies}
\label{sec:compare_vac}
The numerical results presented in the previous subsections, together with the phase‑corrected results in Table~\ref{tab:vac_phase_correction}, demonstrate the excellent accuracy of the integrated pairing residuals. Beyond providing compact analytical
expressions, this agreement reveals an important feature of the spectral geometry.

Although we relax the global minimization constraint, the integrated pairing residual reproduces nearly the entire spectral residual for the configurations considered. This suggests that the complementarity between spectral regions satisfying the common‑phase‑offset condition constitutes the dominant contribution to $R$. This reveals an important conclusion: the common‑phase‑offset condition provides a physically motivated criterion for selecting and combining phase windows, and potentially for identifying complementary baseline configurations.

Another point to note is that, within the dominant atmospheric approximation, the difference between the two vacuum pairing strategies originates from their respective phase factors,
\begin{equation}
    \frac{(\Delta_2\pm\Delta_1)^2}
    {\Delta_1^2+\Delta_2^2}
    =
    1\pm\frac{2\Delta_1\Delta_2}
    {\Delta_1^2+\Delta_2^2},
    \label{eq:vac_pairing_phase_factor}
\end{equation}
where the minus and the plus signs correspond to the neutrino–neutrino and neutrino–antineutrino pairings, respectively. This relation reveals opposite preferences for
energy‑region selection. For pairings within the same appearance channel, a larger relative separation between the oscillation phases enhances spectral complementarity. Concentrating both energy regions around the same oscillation maximum does not generate the zeroth‑order pairing contribution; the first nontrivial common‑phase‑offset pairing arises from combining distinct oscillation maxima. In contrast, for neutrino–antineutrino pairing, spectral complementarity is enhanced when the two oscillation phases are closer together, with the phase factor reaching its maximum when $\Delta_1=\Delta_2$.

\begin{figure}[htbp]
    \centering
    \includegraphics[width=0.6\linewidth]
    {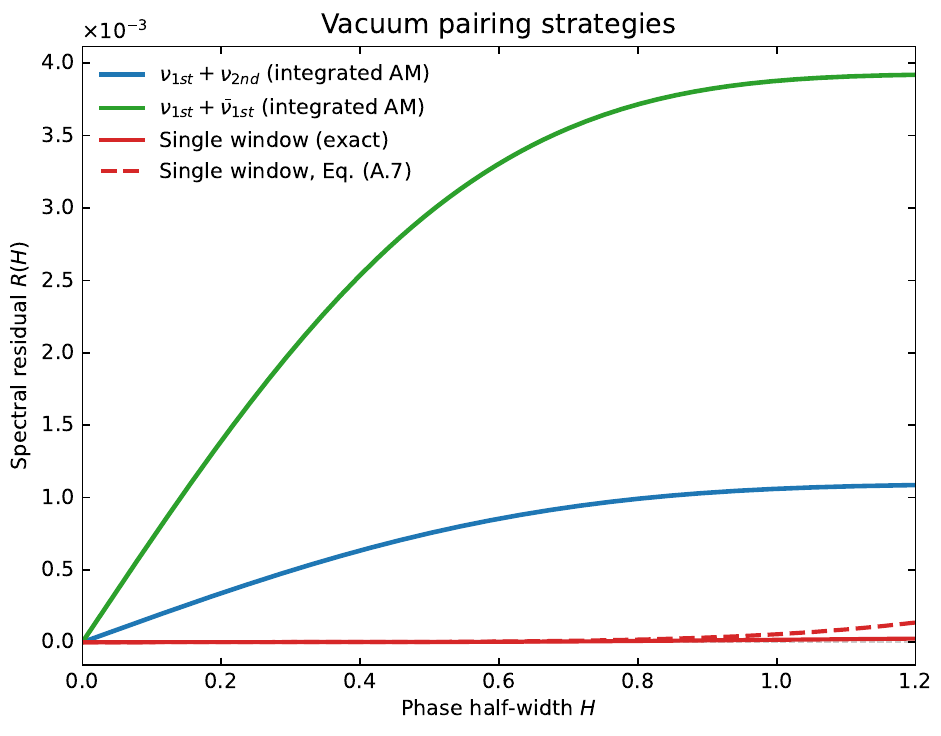}
    \caption{
    Comparison of spectral residuals for three vacuum window configurations: a single window around the first oscillation maximum, the $\nu_{\mathrm{1st}}+\nu_{\mathrm{2nd}}$ pairing, and the $\nu_{\mathrm{1st}}+\bar{\nu}_{\mathrm{1st}}$ pairing. Curves are computed from the phase‑corrected integrated AM expressions Eqs.~\eqref{eq:R_int_corr_vac} and \eqref{eq:R_int_AM_vac_nunubar_corr}. For the single‑window configuration, since Eq.~\eqref{eq:single_window_scaling} is just a leading‑order narrow‑window approximation, both the exact three‑flavor result and the leading‑order narrow‑window approximation are shown.
    }
    \label{fig:vac_pairing_comparison}
\end{figure}

The importance of combining complementary spectral regions can be further understood by comparing the spectral residual of a single window around the first oscillation maximum with that of the paired first and second maxima.
Using Eq.~\eqref{eq:single_window_scaling}, with $\Delta_c=\pi/2$ and the leading‑order expansion of Eq.~\eqref{eq:R_int_atm_vac}, we obtain
\begin{equation}
    \frac{
        R_{\rm single,atm}^{\rm vac}(H)
    }{
        R_{\rm int,atm}^{\rm vac,\nu_{\mathrm{1st}}\nu_{\mathrm{2nd}}}(H)
    }
    =
    \frac{32}{9\pi^4}H^4
    +\mathcal{O}(H^6).
    \label{eq:vac_single_pair_ratio}
\end{equation}
Hereafter, we denote the phase windows around the first and second vacuum oscillation maxima in the neutrino appearance channel by $\nu_{\mathrm{1st}}$ and $\nu_{\mathrm{2nd}}$, respectively, with the corresponding antineutrino windows denoted by $\bar{\nu}_{\mathrm{1st}}$ and $\bar{\nu}_{\mathrm{2nd}}$.
This relation reveals a strong suppression of the single‑window spectral residual relative to that generated by common‑phase‑offset pairing. As illustrated in Fig.~\ref{fig:vac_pairing_comparison}, this hierarchy persists even beyond the validity
of the leading‑order narrow‑window expansion. Over the phase‑width range considered ($H\leq1.2$), the exact spectral residual of the single window remains below $3\%$ of the integrated pairing residual of the first and second oscillation maxima. Therefore, at the spectral‑residual scale considered here, the contribution from such an isolated window is negligible, i.e., $R_{\rm single}\simeq 0$. Furthermore, combining two identical phase windows within the same appearance channel in vacuum gives $R_{\nu_{\mathrm{1st}}+\nu_{\mathrm{1st}}}=2R_{\rm single}$ under equal spectral weights, without introducing additional spectral complementarity. This is consistent with Eq.~\eqref{eq:R_int_AM_vac}, while setting $\Delta_1=\Delta_2$ gives a vanishing integrated pairing residual.

This observation, together with the excellent accuracy of the integrated pairing residuals, motivates a pairing‑based approximation for selecting energy regions.
In this approximation, we retain the contributions from spectral regions satisfying the common‑phase‑offset condition and neglect the residual contributions of isolated windows. Consequently, when no suitable common‑phase‑offset pairing can be identified, we set the corresponding pairing contribution to zero. This approximation allows us to focus on the dominant mechanism of spectral complementarity without explicitly evaluating the full spectral projection for every possible window configuration.

We next compare the relative magnitudes of the spectral residuals generated by the two pairing strategies. As discussed above, neutrino–antineutrino pairing favors nearby oscillation maxima, whereas pairing within the same appearance channel favors maxima
with larger relative phase separations. Although combining the first oscillation maximum with higher‑order maxima can further enhance the spectral complementarity within the dominant atmospheric approximation, the energies of these maxima decrease as $E_n=E_1/(2n-1)$. In practice, the accessible energy regions are limited by the neutrino beam spectrum, interaction cross sections, and detector thresholds. We therefore focus on two representative configurations of practical interest: the $\nu_{\mathrm{1st}}+\nu_{\mathrm{2nd}}$ and $\nu_{\mathrm{1st}}+\bar{\nu}_{\mathrm{1st}}$ pairings.

To obtain an analytical comparison between these two configurations, we expand the integrated pairing residual for a symmetric phase window; for the dominant atmospheric approximation, we obtain the leading $H$ behavior of the integrated pairing residual,
\begin{equation}
    \frac{
        R_{\rm int,atm}^{\rm vac,
        \nu_{\mathrm{1st}}\bar{\nu}_{\mathrm{1st}}}(H)
    }{
        R_{\rm int,atm}^{\rm vac,
        \nu_{\mathrm{1st}}\nu_{\mathrm{2nd}}}(H)
    }
    =
    5\left[
        1-\frac{48}{25\pi^2}H^2
        +\mathcal{O}(H^4)
    \right].
    \label{eq:vac_pairing_ratio_atm}
\end{equation}
Including the higher‑order corrections to $D$ within the AM approximation, we obtain
\begin{equation}
    \frac{
        R_{\rm int,AM}^{\rm vac,
        \nu_{\mathrm{1st}}\bar{\nu}_{\mathrm{1st}}}(H)
    }{
        R_{\rm int,AM}^{\rm vac,
        \nu_{\mathrm{1st}}\nu_{\mathrm{2nd}}}(H)
    }
    \simeq
    4.223\left[
        1-0.233H^2+\mathcal{O}(H^4)
    \right].
    \label{eq:vac_pairing_ratio_AM}
\end{equation}
It should be emphasized that, unlike the narrow‑window expansion developed in \ref{app:narrow_windows}, the expansion of $H$ here is applied to the already established finite‑width integrated pairing residuals. Its purpose is to facilitate
an analytical comparison by revealing their asymptotic behavior as $H\to 0$, since a direct analytical comparison of the original integral expressions is difficult in the absence of simple elementary closed‑form expressions.

In the narrow‑window limit, these asymptotic formulas show that the neutrino‑antineutrino pairing $\nu_{\mathrm{1st}}+\bar{\nu}_{\mathrm{1st}}$ yields a spectral residual roughly a factor of four larger than the same‑channel pairing $\nu_{\mathrm{1st}}+\nu_{\mathrm{2nd}}$. This trend is visualized in Fig.~\ref{fig:vac_pairing_comparison}.

Physically, a larger spectral residual $R$ has important implications for resolving the $\theta_{23}$ octant degeneracy.
Recalling the discussions in Sec.~\ref{sec:theory_framework} and the geometric decomposition in Eq.~\eqref{eq:profiled_decomposition} with the relation $w=1-2\sin^2\theta_{23}$, we obtain the global lower bound
\begin{equation}
    S_{\rm prof}(\theta_{23})
    \geq
    4R
    \left(
        \sin^2\theta_{23}
        -\sin^2\theta_{23}^{0}
    \right)^2.
    \label{eq:theta23_spectral_bound}
\end{equation}
A larger $R$ therefore imposes a stronger constraint on deviations in $\sin^2\theta_{23}$ that cannot be compensated by adjusting $\delta_{\rm CP}$. Although the full profiled spectral distance also contains the mismatch term $m(w)$, the spectral residual $R$ provides a measure of the irreducible sensitivity to $\theta_{23}$ that is independent of the true values of $\theta_{23}$ and $\delta_{\rm CP}$. Our numerical investigations of representative pairing configurations indicate that the enhancement of $R$ is also reflected in the profiled Poisson Asimov deviance. This motivates our focus on enhancing $R$ through spectral complementarity as an analytical strategy for improving the determination of
$\theta_{23}$.

\subsection{Finite‑Width Common Phase Offset Pairings in Matter}
\label{sec:pairing_msw}
In the vacuum case, both the full AM approximation and the dominant atmospheric approximation lead to relatively compact analytical expressions for the spectral residual. In matter, however, our primary objective is to understand how matter effects generate new spectral complementarity or modify the complementarity already present in vacuum.
Recall the two representative vacuum pairing configurations analyzed in Sec.~\ref{sec:compare_vac}: same‑channel pairing of distinct oscillation maxima ($\nu_{\mathrm{1st}}+\nu_{\mathrm{2nd}}$), and neutrino‑antineutrino pairing near the first maximum ($\nu_{\mathrm{1st}}+\bar{\nu}_{\mathrm{1st}}$).
To make the underlying physical mechanisms more transparent, we adopt the dominant atmospheric approximation for $D$, as given in Eq.~\eqref{eq:D_atm}, and perform a perturbative expansion in the matter phase $\beta$, retaining the leading non‑vanishing matter correction for each pairing configuration.

As a common starting point for the following analysis, we expand the two factors entering Eq.~\eqref{eq:pair_residual_ratio} in powers of $\beta$. Defining
\begin{align}
    g(\Delta)\equiv\frac{1}{\Delta}-\cot\Delta,
    \label{eq:g_msw}
\end{align}
we obtain
\begin{align}
    \frac{D_{\rm atm}^{\rm MSW}}{B_{\rm AM}^{\rm MSW}}
    =
    \frac{c_{13}^{2}}{\sigma_0\Delta}
    \left[
        1+\beta g(\Delta)
        +\mathcal{O}(\beta^2)
    \right],
    \label{eq:DB_msw_expansion}
\end{align}
and
\begin{align}
    B_{\rm AM}^{\rm MSW}
    ={}&-2s_{13}^2\sigma_0\Delta\sin^2\Delta\left[
        1+\beta g(\Delta)
        +\mathcal{O}(\beta^2)
    \right].
    \label{eq:B_msw_expansion}
\end{align}
Under the common phase offset condition,  $\sin^2\Delta_i=\cos^2\eta$ for both paired points. Consequently, the spectral amplitude factor entering  Eq.~\eqref{eq:pair_residual_ratio} becomes
\begin{align}
    \frac{B_1^2B_2^2}{B_1^2+B_2^2}
    ={}&4s_{13}^4\sigma_0^2\cos^4\eta
    \frac{\Delta_1^2\Delta_2^2}
    {\Delta_1^2+\Delta_2^2}
    \nonumber\\
    &\times
    \left[
        1+2\frac{
        \Delta_2^2g(\Delta_1)\beta_1+
        \Delta_1^2g(\Delta_2)\beta_2
        }{
        \Delta_1^2+\Delta_2^2
        }
        +\mathcal{O}(\beta^2)
    \right],
    \label{eq:B_factor_msw_expansion}
\end{align}
where $\beta_i$ denotes the signed matter phase of the corresponding propagation channel, accounting for both different baseline configurations and the opposite signs of the matter potential for neutrino and antineutrino propagation.

These expansions provide the basis for investigating the matter-induced and matter-modified spectral complementarity in the following pairing configurations.

\subsubsection{Matter-Induced Spectral Complementarity between Different Baselines}
\label{sec:1_1_pairing_msw}
In the previous vacuum analysis, spectral complementarity arises when the paired phase windows satisfy both conditions in  Eqs.\eqref{eq:AB_collinearity} and \eqref{eq:BD_non_collinearity}. Consider the combination of the same oscillation maximum in the neutrino appearance channel along two different baselines instead. For a common phase offset $\eta$, the oscillation phases are given by
\begin{equation}
    \Delta_1 = \Delta_2 = \frac{\pi}{2}+\eta.
\end{equation}
Due to the $L/E$ scaling symmetry of neutrino oscillations in vacuum, although the condition in Eq.\eqref{eq:AB_collinearity} is satisfied, the condition in Eq.\eqref{eq:BD_non_collinearity} cannot be fulfilled. Therefore, the point-wise pairing residual vanishes throughout the common phase interval, giving
\begin{equation}
    R_{\mathrm{int}}^{\mathrm{vac}}(H)=0.
\end{equation}
The combination of the two baselines provides no additional spectral complementarity beyond the individual vacuum spectra.

However, matter effects break this scaling symmetry through the baseline-dependent matter phase $\beta$. While the ratio $A/B$ remains independent of the matter
potential within the adopted approximation, the ratio $D/B$ acquires a dependence on $\beta$. Consequently, different matter phases can induce spectral complementarity between energy regions around the same vacuum oscillation maximum, even when such
complementarity is absent in vacuum.
Using Eq.\eqref{eq:DB_msw_expansion}, the difference between the ratios $D/B$ at the two paired energy points is given by
\begin{equation}
    \frac{D_1}{B_1}-\frac{D_2}{B_2}
    =
    \frac{c_{13}^2}{\sigma_0\Delta}
    g(\Delta)(\beta_1-\beta_2)
    +O(\beta^2).
\end{equation}
Since the zeroth-order contribution to this difference vanishes, its square is already of order $O(\beta^2)$. To obtain the leading non-vanishing contribution to the pairing residual, it is sufficient to retain only the zeroth-order term in Eq.\eqref{eq:B_factor_msw_expansion},
\begin{equation}
    \frac{B_1^2B_2^2}{B_1^2+B_2^2}
    =
    2s_{13}^4\sigma_0^2\Delta^2\cos^4\eta
    +O(\beta).
\end{equation}
Substituting these expressions into Eq.~\eqref{eq:pair_residual_ratio}, we obtain
\begin{equation}
    R_{\mathrm{pair,atm}}^{\mathrm{MSW}}(\eta)
    =
    2c_{13}^4s_{13}^4
    (\beta_1-\beta_2)^2
    \cos^4\eta\,g^2(\Delta)
    +O(\beta^3).
\end{equation}
At the first oscillation maximum, the corresponding integrated pairing residual is given by
\begin{align}
    R_{\mathrm{int,atm}}^{\mathrm{MSW}}(H)
    ={}&
    2c_{13}^4s_{13}^4(\beta_1-\beta_2)^2
    \nonumber\\
    &\times
    \int_{-H}^{H}
    \cos^4\eta
    \left[
        \frac{1}{\frac{1}{2}\pi+\eta}
        +\tan\eta
    \right]^2
    {\rm d}\eta
    +O(\beta^3).
    \label{eq:1_1_msw_int}
\end{align}

At leading order, the dependence on the matter phases is separated from the dependence on the selected phase region. The matter-induced spectral complementarity is therefore governed by the squared difference between
the two matter phases,
\begin{equation}
    R_{\mathrm{int,atm}}^{\mathrm{MSW}}
    \propto
    (\beta_1-\beta_2)^2
    =
    \frac{1}{4}(V_1L_1-V_2L_2)^2.
\end{equation}
For two baselines with the same constant matter potential, this contribution scales quadratically with their baseline-length difference.

In particular, for the pairing around the first vacuum oscillation maximum, the leading $H$ behavior of the integrated pairing residual is obtained by evaluating
the integrand at $\eta=0$,
\begin{align}
    R_{\mathrm{int,atm}}^{\mathrm{MSW}}(H)
    ={}&
    \frac{16}{\pi^2}
    c_{13}^4s_{13}^4
    (\beta_1-\beta_2)^2H
    \nonumber\\
    &+O(\beta^2H^3,\beta^3H).
\end{align}
Although the common phase offset pairing retains the favorable linear scaling with the phase half-width $H$, its magnitude is additionally suppressed by the squared difference between the matter phases.

\subsubsection{Matter Effects on the Pairing of Different Oscillation Maxima}
\label{sec:1_2_pairing_msw}
In the previous subsection, we demonstrated that matter effects can induce spectral complementarity between two baselines even when their combination introduces no additional spectral complementarity in vacuum. We now return to the $\nu_{\mathrm{1st}}+\nu_{\mathrm{2nd}}$ pairing considered in the vacuum analysis, for which a nonvanishing integrated pairing residual already exists, as given by Eq.~\eqref{eq:R_int_atm_vac}. We investigate how matter effects modify this existing spectral complementarity.

As in the vacuum case, the oscillation phases of the two paired energy points are given by
\begin{equation}
    \Delta_1=\frac{\pi}{2}+\eta,
    \qquad
    \Delta_2=\frac{3\pi}{2}+\eta.
\end{equation}
Here, we allow the two oscillation maxima to correspond to different baselines, with their respective matter phases denoted by $\beta_1$ and $\beta_2$.

Using Eq.~\eqref{eq:DB_msw_expansion}, the difference between the ratios $D/B$ at the two paired energy points is given by
\begin{align}
    \frac{D_1}{B_1}-\frac{D_2}{B_2}
    ={}&
    \frac{c_{13}^2}{\sigma_0}
    \frac{\pi}{\Delta_1\Delta_2}
    \nonumber\\
    &\times
    \left[
        1+\frac{
            \Delta_2g(\Delta_1)\beta_1
            -\Delta_1g(\Delta_2)\beta_2
        }{\pi}
        +\mathcal{O}(\beta^2)
    \right],
    \label{eq:DB_difference_two_maxima_msw}
\end{align}
where we have used $\Delta_2-\Delta_1=\pi$.
Since both phase windows belong to the neutrino-appearance channel, the spectral amplitude factor is given by Eq.~\eqref{eq:B_factor_msw_expansion} with their respective matter phases $\beta_1$ and $\beta_2$. Substituting these expressions into Eq.~\eqref{eq:pair_residual_ratio}, we obtain
\begin{align}
    R_{\rm pair,atm}^{\rm MSW}(\eta)
    ={}&
    R_{\rm pair,atm}^{\rm vac}(\eta)
    \Bigg\{
        1
        \nonumber\\
        &+2\beta_1 g(\Delta_1)
        \left(
            \frac{\Delta_2}{\pi}
            +\frac{\Delta_2^2}
            {\Delta_1^2+\Delta_2^2}
        \right)
        \nonumber\\
        &-2\beta_2 g(\Delta_2)
        \left(
            \frac{\Delta_1}{\pi}
            -\frac{\Delta_1^2}
            {\Delta_1^2+\Delta_2^2}
        \right)
        \nonumber\\
        &+\mathcal{O}(\beta^2)
    \Bigg\},
    \label{eq:R_pair_two_maxima_msw}
\end{align}
where the vacuum pairing residual under the dominant atmospheric approximation is given by
\begin{equation}
    R_{\rm pair,atm}^{\rm vac}(\eta)
    =
    4c_{13}^4s_{13}^4
    \frac{\pi^2\cos^4\eta}
    {\Delta_1^2+\Delta_2^2}.
    \label{eq:R_pair_atm_two_maxima_vac}
\end{equation}

The matter corrections associated with $\beta_1$ and $\beta_2$ generally yield different integrals. Integrating the point-wise pairing residual over the common phase offset, we obtain
\begin{align}
    R_{\rm int,atm}^{\rm MSW}(H)
    ={}&
    R_{\rm int,atm}^{\rm vac}(H)
    \nonumber\\
    &+2\beta_1\int_{-H}^{H}
    R_{\rm pair,atm}^{\rm vac}(\eta)
    g(\Delta_1)
    \left(
        \frac{\Delta_2}{\pi}
        +\frac{\Delta_2^2}{\Delta_1^2+\Delta_2^2}
    \right){\rm d}\eta
    \nonumber\\
    &-2\beta_2\int_{-H}^{H}
    R_{\rm pair,atm}^{\rm vac}(\eta)
    g(\Delta_2)
    \left(
        \frac{\Delta_1}{\pi}
        -\frac{\Delta_1^2}{\Delta_1^2+\Delta_2^2}
    \right){\rm d}\eta
    \nonumber\\
    &+\mathcal{O}(\beta^2).
    \label{eq:R_int_atm_msw_two_maxima}
\end{align}

To examine the relative magnitudes of the matter corrections associated with the two oscillation maxima, we consider the leading $H$ behavior of the integrated pairing residual. Following the procedure described in \ref{app:3_3_2_app}, we obtain
\begin{align}
    \frac{
        R_{\rm int,atm}^{\rm MSW}(H)
    }{
        R_{\rm int,atm}^{\rm vac}(H)
    }
    \simeq{}&
    1+\frac{8}{15\pi}
    \Big[
        18\beta_1(1-0.008H^2)-\beta_2(1+0.061H^2)
    \Big]
    \nonumber\\
    &+\mathcal{O}(\beta H^4,\beta^2).
    \label{eq:R_ratio_msw_two_maxima}
\end{align}
This relation reveals a pronounced asymmetry between the matter corrections associated with the two oscillation maxima. For positive matter phases, the contribution associated with the first maximum enhances the spectral complementarity, whereas that associated with the second maximum suppresses it. At leading order in $H$, the coefficient of $\beta_1$ is eighteen times larger in magnitude than that of $\beta_2$,
while the relatively small $H^2$ corrections suggest that this hierarchy is weakly dependent on the phase half-width at the order considered.

More importantly, this asymmetry provides a physical criterion for selecting complementary energy regions. When combining the first and second oscillation maxima, matter effects favor selecting the first maximum from a baseline with a large matter phase ($\beta=\frac{VL}{2}$), while the choice of baseline for the second maximum is comparatively less important for comparable matter phases. For comparable matter densities, this implies that priority should be given to the first oscillation maximum of a long baseline.

\subsubsection{Matter Effects on Neutrino–Antineutrino Pairings}
\label{sec:nu_barnu_pair}
We continue to discuss how matter effects modify the spectral complementarity between neutrino and antineutrino appearance channels around the first vacuum oscillation maximum. As in the vacuum case, the oscillation phases of the two paired energy points are given by
\begin{align}
    \Delta_\nu=\frac{\pi}{2}+\eta,\qquad
    \Delta_{\bar{\nu}}=\frac{\pi}{2}-\eta.
\end{align}
Here, we allow the two appearance channels to correspond to different baselines, with the magnitudes of their respective matter phases denoted by $\beta_\nu$ and $\beta_{\bar{\nu}}$.

While the ratio $D_\nu/B_\nu$ is given by Eq.~\eqref{eq:DB_msw_expansion}, the corresponding ratio for the antineutrino channel can be obtained by reversing 
both the matter potential and the sign of $B$, yielding
\begin{align}
    \frac{D_{\bar{\nu}}}{B_{\bar{\nu}}}
    =
    -\frac{c_{13}^2}{\sigma_0\Delta_{\bar{\nu}}}
    \left[
        1-\beta_{\bar{\nu}}g(\Delta_{\bar{\nu}})
        +\mathcal{O}(\beta^2)
    \right].
    \label{eq:DB_antinu_msw_expansion}
\end{align}
Consequently, the difference between the ratios $D/B$ at the two paired energy points becomes
\begin{align}
    \frac{D_\nu}{B_\nu}
    -\frac{D_{\bar{\nu}}}{B_{\bar{\nu}}}
    ={}&
    \frac{c_{13}^2}{\sigma_0}
    \frac{\pi}{\Delta_\nu\Delta_{\bar{\nu}}}
    \nonumber\\
    &\times
    \left[
        1+
        \frac{
            \Delta_{\bar{\nu}}g(\Delta_\nu)\beta_\nu
            -\Delta_\nu g(\Delta_{\bar{\nu}})
            \beta_{\bar{\nu}}
        }{\pi}
        +\mathcal{O}(\beta^2)
    \right],
    \label{eq:DB_difference_nu_antinu_msw}
\end{align}
where we have used $\Delta_\nu+\Delta_{\bar{\nu}}=\pi$.
Substituting Eq.~\eqref{eq:DB_difference_nu_antinu_msw} and the spectral amplitude factor in Eq.~\eqref{eq:B_factor_msw_expansion}, with $\beta_1=\beta_\nu$ and $\beta_2=-\beta_{\bar{\nu}}$, into Eq.~\eqref{eq:pair_residual_ratio}, we obtain
\begin{align}
    R_{\rm pair,atm}^{\rm MSW,\nu\bar{\nu}}(\eta)
    ={}&
    R_{\rm pair,atm}^{\rm vac,\nu\bar{\nu}}(\eta)
    \Bigg\{
        1
        \nonumber\\
        &+2\beta_\nu g(\Delta_\nu)
        \left(
            \frac{\Delta_{\bar{\nu}}}{\pi}
            +\frac{\Delta_{\bar{\nu}}^2}
            {\Delta_\nu^2+\Delta_{\bar{\nu}}^2}
        \right)
        \nonumber\\
        &-2\beta_{\bar{\nu}}g(\Delta_{\bar{\nu}})
        \left(
            \frac{\Delta_\nu}{\pi}
            +\frac{\Delta_\nu^2}
            {\Delta_\nu^2+\Delta_{\bar{\nu}}^2}
        \right)
        \nonumber\\
        &+\mathcal{O}(\beta^2)
    \Bigg\},
    \label{eq:R_pair_nu_antinu_msw}
\end{align}
where, from Eq.~\eqref{eq:R_pair_AM_vac_nunubar}, the vacuum pairing residual under the dominant atmospheric approximation is given by
\begin{align}
    R_{\rm pair,atm}^{\rm vac,\nu\bar{\nu}}(\eta)
    =
    4c_{13}^4s_{13}^4
    \frac{\pi^2\cos^4\eta}
    {\Delta_\nu^2+\Delta_{\bar{\nu}}^2}.
    \label{eq:R_pair_atm_nu_nubar}
\end{align}

For symmetric phase windows with a common half-width $H$, we note that
\begin{align}
    \Delta_\nu(-\eta)
    &=\Delta_{\bar{\nu}}(\eta),\\
    R_{\rm pair,atm}^{\rm vac,\nu\bar{\nu}}(-\eta)
    &=R_{\rm pair,atm}^{\rm vac,\nu\bar{\nu}}(\eta).
\end{align}
Therefore, the coefficients of $\beta_\nu$ and $-\beta_{\bar{\nu}}$ in Eq.~\eqref{eq:R_pair_nu_antinu_msw} yield identical integrals over the symmetric phase interval. The integrated pairing residual therefore reduces to
\begin{align}
    R_{\rm int,atm}^{\rm MSW,\nu\bar{\nu}}(H)
    ={}&
    R_{\rm int,atm}^{\rm vac,\nu\bar{\nu}}(H)
    \nonumber\\
    &+8\pi^2c_{13}^4s_{13}^4
    (\beta_\nu-\beta_{\bar{\nu}})
    \nonumber\\
    &\times\int_{-H}^{H}
    \frac{\cos^4\eta}
    {\Delta_\nu^2+\Delta_{\bar{\nu}}^2}
    \left(\frac{1}{\Delta_\nu}+\tan\eta\right)\left(
        \frac{\Delta_{\bar{\nu}}}{\pi}
        +\frac{\Delta_{\bar{\nu}}^2}
        {\Delta_\nu^2+\Delta_{\bar{\nu}}^2}
    \right){\rm d}\eta\nonumber\\
    &+\mathcal{O}(\beta^2).
    \label{eq:R_int_atm_msw_nunubar}
\end{align}
An immediate consequence is that the first-order matter correction vanishes when neutrinos and antineutrinos propagate along the same baseline, for which $\beta_\nu=\beta_{\bar{\nu}}$. 

Motivated by this cancelation, in \ref{app:3_3_3_app}, we investigate the leading $H$ behavior of the normalized integrated pairing residual while extending the matter expansion to second order in $\beta$. The resulting expression is approximately given by
\begin{align}
    \frac{R_{\rm int,atm}^{\rm MSW,\nu\bar{\nu}}(H)}
    {R_{\rm int,atm}^{\rm vac,\nu\bar{\nu}}(H)}
    \simeq{}&1+
    (1.273-0.207H^2)
    (\beta_\nu-\beta_{\bar{\nu}})
    \nonumber\\
    &+(0.513-0.295H^2)
    (\beta_\nu-\beta_{\bar{\nu}})^2
    \nonumber\\
    &-(0.399-0.0661H^2)
    (\beta_\nu+\beta_{\bar{\nu}})^2.
    \label{eq:R_int_msw_nunubar_approx}
\end{align}
For neutrino--antineutrino pairings along the same baseline, the above expression reduces to
\begin{align}
    \frac{R_{\rm int,atm}^{\rm MSW,\nu\bar{\nu}}(H)}
    {R_{\rm int,atm}^{\rm vac,\nu\bar{\nu}}(H)}
    \simeq
    1-(1.595-0.265H^2)\beta^2.
    \label{eq:R_int_msw_nunubar_same_baseline}
\end{align}
Within the perturbative regime considered here, matter effects tend to suppress the spectral complementarity of neutrino–antineutrino pairings along the same baseline at leading non‑vanishing order. In contrast, pairing neutrino and antineutrino appearance channels along different baselines enhances spectral complementarity already at first order in the matter phase.
This matter‑driven enhancement acts in addition to the vacuum‑limit complementarity established in Sec.~\ref{sec:compare_vac}.
For positive matter phases, this enhancement favors configurations satisfying $\beta_\nu>\beta_{\bar{\nu}}$. For comparable matter densities, this points toward combining the neutrino appearance channel on a longer baseline with the antineutrino appearance channel on a shorter baseline.

\section{Application to Huizhou–JUNO and Huizhou–CJPL}
\label{sec:application}
This section applies the spectral-pairing criteria developed in
Secs.~\ref{sec:theory_framework}--\ref{sec:spectral} to the proposed Huizhou two-baseline configuration. The goal is not to perform a full sensitivity fit, but to identify the most informative combinations of energy regions,
particle species, and baselines for lifting the $\theta_{23}$--$\delta_{\rm CP}$ degeneracy. Taking the prospective baselines and targeted energy ranges
as experimental inputs, we compare the three pairing classes systematically and identify a favorable composite three-region configuration that exploits the contrasting matter-effect regimes of the two baselines.

\subsection{Neutrino Pairings across Oscillation Maxima}
\label{sec:application_nu_pair}
We first consider the selection and combination of energy regions in the neutrino appearance channel. Within the envisaged beam energy ranges, the Huizhou--JUNO baseline primarily targets the first oscillation maximum, whereas the Huizhou--CJPL
baseline targets both the first and second oscillation maxima. We denote the phase windows corresponding to the selected energy regions by JUNO$_1$, CJPL$_1$, and CJPL$_2$, respectively.

According to the discussion in Sec.\ref{sec:pairing_vac}, pairing energy regions around different oscillation maxima provides a non-vanishing integrated pairing residual through their complementary spectral responses. These considerations motivate us to first examine the two possible combinations of different oscillation maxima,
\begin{align}
    &\mathrm{JUNO}_1+\mathrm{CJPL}_2,
    \\
    &\mathrm{CJPL}_1+\mathrm{CJPL}_2.
\end{align}
Both configurations yield the same spectral residual in vacuum for identical phase windows due to the $L/E$ scaling symmetry. 

To compare these two configurations, we recall the leading matter correction derived in Sec.\ref{sec:1_2_pairing_msw}, 
\begin{align}
    \frac{R_{\rm int,atm}^{\rm MSW}(H)}
    {R_{\rm int,atm}^{\rm vac}(H)}
    &\simeq
    1+\frac{8}{15\pi}(18\beta_1-\beta_2)
    \nonumber\\
    &=1+\frac{4V}{15\pi}(18L_1-L_2),
\end{align}
where we have neglected the higher-order contributions in $\beta$ and $H$ and assumed the same constant matter potential for both baselines.
Adopting a representative crustal matter density of $\rho=2.8~{\rm g/cm^3}$ and an electron fraction of $Y_e=0.5$, we obtain
\begin{align}
    \beta_{\rm JUNO}&\simeq0.0718,
    \\
    \beta_{\rm CJPL}&\simeq0.4061.
\end{align}
For the two candidate configurations, we obtain
\begin{align}
    \mathrm{JUNO}_1+\mathrm{CJPL}_2:
    &\quad
    \frac{R_{\rm int,atm}^{\rm MSW}}
    {R_{\rm int,atm}^{\rm vac}}
    \simeq 1.150,
    \\
    \mathrm{CJPL}_1+\mathrm{CJPL}_2:
    &\quad
    \frac{R_{\rm int,atm}^{\rm MSW}}
    {R_{\rm int,atm}^{\rm vac}}
    \simeq 2.172.
\end{align}
Although these values should be interpreted as order-of-magnitude estimates rather than precise quantitative predictions, our numerical checks support the hierarchy predicted by the analytical expressions, with matter-induced enhancements of $\mathcal{O}(10\%)$ and $\mathcal{O}(100\%)$, respectively. A similar trend is also observed in the Poisson Asimov deviance under the assumption of uniform exposure.

Therefore, to make full use of the matter-induced enhancement of spectral complementarity, we favor the combination of the first and second oscillation maxima along the CJPL baseline, namely $\mathrm{CJPL}_1+\mathrm{CJPL}_2$. This conclusion is also consistent with the wide-band beam design of DUNE, which aims to access both the first and second oscillation maxima along its 1300 km baseline. While DUNE’s design is driven by a broader set of experimental considerations, our spectral-geometry analysis provides a complementary analytical perspective on the advantage of such a configuration for disentangling \(\theta_{23}\) and \(\delta_{\rm CP}\).

\subsection{Neutrino--Antineutrino Pairings across Baselines}
\label{sec:application_nunubar_pair}
Having selected the combination of the first and second oscillation maxima along the CJPL baseline, we now investigate how the JUNO baseline can be further utilized to enhance spectral complementarity.

As discussed in Sec.~\ref{sec:compare_vac}, pairing the same oscillation maximum within the same appearance channel introduces no additional spectral complementarity in vacuum. In contrast, neutrino–antineutrino pairings near the first maximum exhibit stronger intrinsic spectral complementarity, as established in that section.

Although matter effects can induce spectral complementarity between $\mathrm{JUNO}_1$ and $\mathrm{CJPL}_1$, as demonstrated in Sec.~\ref{sec:1_1_pairing_msw}, the magnitude of this contribution is relatively small. Comparing Eqs.~\eqref{eq:1_1_msw_int}, \eqref{eq:R_int_atm_msw_two_maxima}, and \eqref{eq:R_int_atm_msw_nunubar}, we find that, for identical phase widths, the matter‑induced pairing residual from the same‑maximum cross‑baseline configuration is only at the level of a few percent ($\sim 1$–$5\%$) of those generated by the other two pairing mechanisms. This motivates us to prioritize neutrino–antineutrino complementarity over the matter‑induced complementarity between identical oscillation maxima within the neutrino channel.

We next investigate how the neutrino and antineutrino appearance channels should be distributed between the two baselines. Four elementary pairing configurations can be constructed by combining the first oscillation maxima of the neutrino and antineutrino channels along the two baselines. Using Eq.~\eqref{eq:R_int_msw_nunubar_approx} and the
matter phases adopted in the previous subsection, we obtain
\begin{align}
    \mathrm{CJPL}_1+\overline{\mathrm{CJPL}}_1:
    &\quad
    \frac{R_{\rm int,atm}^{\rm MSW}}
    {R_{\rm int,atm}^{\rm vac}}
    \simeq 0.737+0.0436H^2,
    \\
    \mathrm{CJPL}_1+\overline{\mathrm{JUNO}}_1:
    &\quad
    \frac{R_{\rm int,atm}^{\rm MSW}}
    {R_{\rm int,atm}^{\rm vac}}
    \simeq 1.392-0.0869H^2,
    \\
    \mathrm{JUNO}_1+\overline{\mathrm{JUNO}}_1:
    &\quad
    \frac{R_{\rm int,atm}^{\rm MSW}}
    {R_{\rm int,atm}^{\rm vac}}
    \simeq 0.992+0.00136H^2,
    \\
    \mathrm{JUNO}_1+\overline{\mathrm{CJPL}}_1:
    &\quad
    \frac{R_{\rm int,atm}^{\rm MSW}}
    {R_{\rm int,atm}^{\rm vac}}
    \simeq 0.541+0.0512H^2.
\end{align}
The above comparison reveals a clear preference for the combination of the neutrino appearance channel along the CJPL baseline and the antineutrino appearance channel along the JUNO baseline. While matter effects suppress the integrated pairing residual in the other three configurations at leading order in $H$, they provide a substantial enhancement in $\mathrm{CJPL}_1+\overline{\mathrm{JUNO}}_1$. Recalling that the common phase half-width is restricted to $0<H<\pi/2$, the $H^2$ corrections do not alter this hierarchy within the adopted expansion. Furthermore, numerical evaluations of the integrated pairing residuals without expanding in either $H$ or $\beta$ confirm that this hierarchy is preserved throughout the considered phase-width range.

It should also be noted that the first oscillation maximum along JUNO can be paired with the second maximum along CJPL. However, the vacuum analysis in Sec.\ref{sec:compare_vac} also favors the neutrino--antineutrino pairing in this case. Our numerical evaluations of the corresponding integrated pairing residuals in matter indicate that this preference is preserved. Therefore, the additional pairing possibility with the second maximum along CJPL further supports the selection of the antineutrino appearance channel along JUNO.

Combining the above considerations with those of the previous subsection, we are naturally led to the following dual-baseline configuration:
\begin{align}
    \mathrm{CJPL}_1
    +\mathrm{CJPL}_2
    +\overline{\mathrm{JUNO}}_1.
\end{align}
This configuration simultaneously exploits the spectral complementarity between different oscillation maxima and that between neutrino and antineutrino appearance channels, while taking advantage of the contrasting matter effects along the two baselines. Although the common phase offset framework can be naturally extended to the simultaneous pairing of three or more energy regions, the present study focuses on elementary two-region pairings to provide analytical guidance for configuration selection. A systematic investigation of multi-region pairings is left for future work.

It should be emphasized that the proposed configuration $\mathrm{CJPL}_1+\mathrm{CJPL}_2+ \overline{\mathrm{JUNO}}_1$ is motivated by the analytical comparison of elementary two-region pairings, rather than by an optimization of the experimental neutrino and antineutrino running fractions. 

For instance, in the extreme case where the event statistics at JUNO greatly exceed those at CJPL, the spectral information from JUNO would dominate the joint analysis. According to our discussion in Sec.\ref{sec:compare_vac}, neutrino--antineutrino
complementarity around the first oscillation maximum would then favor the inclusion of both appearance channels along the JUNO baseline. A similar argument applies when the two detectors provide substantially different measurement precisions. Even though phase-matched spectra within the same appearance channel are equivalent in vacuum due to the $L/E$ scaling symmetry, additional measurements of such spectra can improve the precision of existing spectral information without introducing new spectral directions.

These examples illustrate how differences in event statistics and detector performance between the two baselines may favor mixed running strategies over the configuration examined here. Since the present spectral‑geometry analysis focuses on the intrinsic complementarity of oscillation probability spectra and does not incorporate experiment‑specific event weights or detector responses, a systematic investigation of the interplay between spectral complementarity, event statistics, and detector performance is left for future work. Throughout this section we assume a known normal neutrino mass ordering. Degeneracies associated with mass‑ordering uncertainty are not treated here and are deferred to future joint analyses.

\section{Discussions and Conclusions}
\label{sec:discussions}

We have investigated the spectral geometry underlying the
$\theta_{23}$--$\delta_{\rm CP}$ octant degeneracy and developed
energy‑region complementarity as an analytical strategy to improve its
resolution. The central quantity in our analysis is the spectral residual
$R \equiv |D_\perp|^2$, defined as the squared norm of the component of the
spectral coefficient $D$ that cannot be absorbed into the subspace spanned
by the CP‑dependent spectral vectors $A$ and $B$. Within the geometric
decomposition of the appearance probability, $R$ quantifies the part of
the spectral mismatch that survives marginalization over the nuisance
parameter $\delta_{\rm CP}$. A non-vanishing residual can be realized for
configurations satisfying the common‑phase‑offset pairing condition,
where the CP‑dependent vectors $A$ and $B$ become collinear at two
distinct phase points while the corresponding $D/B$ ratios differ. This
geometric mechanism yields zeroth‑order contributions to $R$, avoiding the
strong higher‑order suppression present for single windows or generic
two‑window combinations.
 
In vacuum and within the dominant atmospheric approximation, different
pairing classes exhibit characteristic scaling with the common phase
half‑width $H$: a single narrow window gives $R\propto H^5$, generic
two-window combinations yield $R\propto H^3$, while common‑phase‑offset
pairings produce $R\propto H$. The integrated pairing residual
$R_{\rm int}$, obtained by point‑wise minimization at each phase offset,
constitutes a mathematical lower bound for the full spectral residual.
Numerically, it accounts for more than $99\%$ of the full residual within
the Asano–Minakata approximation for the window‑width range considered;
a phase‑corrected prescription given in \ref{app:phase_correction} further reduces
deviations from the exact three‑flavor result. Between the two leading
vacuum pairing strategies, neutrino–antineutrino pairings near the first
oscillation maximum generate a substantially larger residual than
same‑channel pairings of different oscillation maxima.

Matter effects modify spectral complementarity in two qualitatively
distinct ways. For configurations with vanishing complementarity in vacuum,
such as pairing the same oscillation maximum across two different baselines,
matter breaks the $L/E$ scaling symmetry and induces a residual scaling
as $(\beta_1-\beta_2)^2$. For pairings that already possess nonzero
complementarity in vacuum, matter rescales the existing residual.
Pairing the first and second oscillation maxima shows a strong asymmetry:
the spectral complementarity is enhanced by the matter phase of the first
maximum and weakly suppressed by that of the second maximum. For
neutrino–antineutrino pairings around the first maximum, the first‑order
matter correction cancels when both channels share the same baseline, and
leading‑order modifications only enter at second order and tend to suppress
the residual. By contrast, placing neutrino and antineutrino channels on
different baselines preserves a first‑order correction capable of enhancing
complementarity for $\beta_\nu>\beta_{\bar\nu}$.

These spectral‑pairing criteria have been applied to the prospective
Huizhou two‑baseline setup, combining a short baseline to JUNO with weak
matter effects and a long baseline toward CJPL experiencing substantial
Earth‑matter modification. Taking the prospective baselines and targeted energy
ranges as experimental inputs, our spectral-pairing analysis provides an analytical basis for selecting complementary energy regions and assigning the neutrino and antineutrino appearance channels to the two baselines. Our spectral‑pairing analysis then selects favorable energy‑region combinations given this experimental setup. Among same‑channel inter‑maxima options, $\mathrm{CJPL}_1+\mathrm{CJPL}_2$ achieves stronger
matter‑driven enhancement than $\mathrm{JUNO}_1+\mathrm{CJPL}_2$.
Among the four elementary neutrino–antineutrino cross‑baseline
configurations, $\mathrm{CJPL}_1+\overline{\mathrm{JUNO}}_1$ yields the
largest spectral residual. The theoretically viable same‑maximum
inter‑baseline pairing produces only a modest residual for the Huizhou
parameter set because its magnitude scales with $(\beta_1-\beta_2)^2$ and
the difference between the two matter phases is moderate. Combining these
results leads to the composite three‑region configuration
$\mathrm{CJPL}_1+\mathrm{CJPL}_2+\overline{\mathrm{JUNO}}_1$, which
simultaneously exploits complementarity across oscillation maxima and
across particle species while taking advantage of the contrasting
matter‑effect regimes of the two baselines. Similar hierarchical trends
are observed in Poisson Asimov deviance under uniform‑exposure
assumptions, although quantitative differences appear once flux and detector effects are incorporated.

This observation resonates with the broadband strategy pursued by DUNE,
which also targets multiple oscillation maxima on its long‑baseline
path. Our spectral‑geometry framework offers an independent analytical
perspective on why multi‑maximum configurations help disentangle the
octant of $\theta_{23}$ from the CP phase $\delta_{\rm CP}$.

Earlier analytical works by Minakata and Parke investigated $\theta_{23}$ determination at single oscillation maxima. In comparison, this work generalizes the common‑phase‑offset pairing idea to finite‑width phase windows and matter‑modified propagation, systematically compares three pairing strategies, and derives practical configuration‑selection criteria for multi‑baseline facilities.

\paragraph{Approximations and caveats}
Several working approximations underpin our analytical results and should
be kept in mind when interpreting the findings.
First, our spectral analysis builds on the Asano–Minakata $\sqrt{\epsilon}$
perturbation expansion retaining terms up to $\mathcal O(\epsilon^2)$, and
we frequently adopt the dominant-atmospheric approximation for the
spectral coefficient $D$. The expansion in the matter phase $\beta$ is primarily intended to reveal the leading physical mechanisms of matter-induced and matter-modified spectral complementarity, rather than to provide precise quantitative predictions.
Second, matter effects are computed assuming a constant crust-like Earth
density; density variations along the neutrino propagation path
are neglected.
Third, the integrated pairing residual $R_{\rm int}$ provides a mathematical
lower bound for the full spectral residual. Its close numerical agreement
with the full residual holds only within the examined parameter range and
under the approximations adopted here.
Fourth, the spectral residual $R$ is a probability-level geometric proxy
for the intrinsic discriminating power, evaluated at fixed reference oscillation
parameters. It does not incorporate neutrino fluxes, cross sections,
detector response, backgrounds, or systematic uncertainties, and therefore
cannot be directly interpreted as a complete experimental sensitivity
estimate.
Fifth, the neutrino mass ordering is assumed known throughout this work;
degeneracies tied to mass-ordering uncertainty are not explicitly treated
and would require dedicated joint analysis.

We stress that our analytical formalism is built for elementary two‑region pairings. The proposed three‑region configuration $\mathrm{CJPL}_1+\mathrm{CJPL}_2+\overline{\mathrm{JUNO}}_1$ is constructed by combining two favorable two‑pairing channels. A rigorous multi‑region spectral‑pairing formalism is left for future investigation.

Although the common‑phase‑offset framework can be naturally extended to
simultaneous pairing of three or more energy regions, the present work
restricts itself to elementary two‑region pairings to keep the analytical
guidance for configuration selection transparent. A systematic
investigation of multi‑region pairings, together with full numerical
sensitivity studies incorporating realistic beam, detector and systematic
modeling, is left for future work.

\section*{Acknowledgments}
This work was supported in part by the State Key Research and Development Program of China (Grant No. 2022YFA1604700), and the National Natural Science Foundation of China under Grant Nos. 12441513 and 12127808.

\appendix
\section{Narrow-Window Expansion of the Spectral Residual}
\label{app:narrow_windows}

\subsection{Single Narrow Window}
In this section, we use Taylor expansions to derive the leading-order behavior of the spectral residual $R$ within the narrow-window limit in vacuum.

From Eqs.\,\eqref{eq:A_AM}--\eqref{eq:D_AM}, we take the vacuum limit ($\beta=0$) and retain only the leading atmospheric contribution to $D$, yielding
\begin{equation}
\frac{D}{B}=\frac{c_{13}^2}{\sigma_0\Delta},
\qquad
\frac{A}{B}=-\cot\Delta.
\end{equation}
Here, $\sigma_0$ denotes the fixed combination of mixing parameters defined in Eq.\,\eqref{eq:sigma_definition}.

We consider a narrow window centered at $\Delta_c$, parameterized by
\begin{equation}
\Delta=\Delta_c+t,\qquad t\in[-H,H],
\end{equation}
where $H$ denotes the half-width of the window in the oscillation phase.

Expanding the two ratios around $\Delta_c$ up to second order in $t$, we obtain
\begin{align}
\frac{D}{B}
&=
\frac{c_{13}^2}{\sigma_0}\left[\frac{1}{\Delta_c}
-\frac{t}{\Delta_c^2}
+\frac{t^2}{\Delta_c^3}\right]
+\mathcal{O}(t^3),
\\
\frac{A}{B}
&=
-\cot\Delta_c
+\csc^2\Delta_c\,t
-\csc^2\Delta_c\cot\Delta_c\,t^2
+\mathcal{O}(t^3).
\nonumber
\end{align}

Using the phase-weighted inner product, the spectral residual reads
\begin{equation}
R=\min_{a,b}\int_{-H}^{H}
B^2(t)
\left(\frac{D}{B}-a\frac{A}{B}-b\right)^2 {\rm d}t.
\end{equation}
For a sufficiently narrow window, $B(t)\approx B_c=B(\Delta_c)$ at leading order, with corrections of order $\mathcal{O}(t)$. This approximation is adopted for the power-counting analysis below.

The projection coefficient $a$ is chosen to cancel the linear term at leading order, giving
\begin{equation}
a=-\frac{c_{13}^2\sin^2\Delta_c}{\sigma_0\Delta_c^2}
+\mathcal{O}(H^2).
\label{eq:single_narrow_window_a}
\end{equation}
The constant offset $b$ is then adjusted to absorb the constant contribution and the mean of the quadratic term over the interval. The remaining residual becomes
\begin{equation}
\frac{D}{B}-a\frac{A}{B}-b
=
\frac{c_{13}^2(1-\Delta_c\cot\Delta_c)}{\sigma_0\Delta_c^3}
\left(t^2-\frac{H^2}{3}\right)
+\mathcal{O}(H^3).
\label{eq:single_narrow_window_b}
\end{equation}

Using the identification $D_c=c_{13}^2B_c/(\sigma_0\Delta_c) = -2 c_{13}^2s_{13}^2\sin^2\Delta_c$ consistent with the AM perturbation scheme, the spectral residual is
\begin{align}
R_{\rm single, atm}^{\rm vac}
&=
\frac{D_c^2\left(1-\Delta_c\cot\Delta_c\right)^2}{\Delta_c^4}
\int_{-H}^{H}
\left(t^2-\frac{H^2}{3}\right)^2 {\rm d}t
+\mathcal{O}(H^7)
\nonumber
\\
&=
\frac{32}{45}c_{13}^4 s_{13}^4
\operatorname{sinc}^4\Delta_c
\left(1-\Delta_c\cot\Delta_c\right)^2 H^5
+\mathcal{O}(H^7).
\label{eq:single_window_scaling}
\end{align}
Therefore, for a generic single narrow window, the spectral residual is suppressed by the fifth power of the phase width.

\subsection{Two Generic Narrow Windows}
We next treat two narrow windows centered at $\Delta_1$ and $\Delta_2$, sharing the same phase half-width $H$. Following the Taylor expansion procedure of the previous subsection, the spectral residual generalizes to
\begin{equation}
R=\min_{a,b}\sum_{i=1}^{2}
\int_{-H}^{H} B_i^2(t)
\left(\frac{D}{B}-a\frac{A}{B}-b\right)^2 {\rm d}t.
\end{equation}

Unlike the single-window case, the two free parameters are first used to eliminate the constant terms at both window centers simultaneously:
\begin{equation}
\frac{c_{13}^2}{\sigma_0\Delta_i}
+a_0\cot\Delta_i - b_0 = 0,
\qquad i=1,2.
\label{eq:double_narrow_window_b}
\end{equation}
For a generic configuration with $\cot\Delta_1\neq\cot\Delta_2$, the unique solution is
\begin{equation}
a_0=\frac{c_{13}^2}{\sigma_0}
\frac{\Delta_1^{-1}-\Delta_2^{-1}}
{\cot\Delta_2-\cot\Delta_1}.
\end{equation}
The optimal projection coefficients satisfy $a=a_0+\mathcal{O}(H^2)$ and $b=b_0+\mathcal{O}(H^2)$.

In general, the linear terms cannot be canceled simultaneously for both windows. The residual is therefore dominated by the linear contributions inside each window, yielding
\begin{align}
R_{\rm double, atm}^{\rm vac}
&=
\frac{2H^3}{3}
\sum_{i=1}^{2}B_i^2
\left(
\frac{c_{13}^2}{\sigma_0\Delta_i^2}
+a_0\csc^2\Delta_i
\right)^2
+\mathcal{O}(H^5)
\nonumber
\\
&=
\frac{8}{3}c_{13}^4 s_{13}^4 H^3
\sum_{i=1}^{2}
\left(
\frac{\sin^2\Delta_i}{\Delta_i}
+\sigma_0 \frac{a_0}{c_{13}^2} \Delta_i
\right)^2
+\mathcal{O}(H^5).
\label{eq:two_window_scaling}
\end{align}

In summary, for two generic narrow windows, the spectral residual scales as $H^3$. This contrasts with the single-window result, where the residual exhibits the stronger $H^5$ suppression. The power-counting argument above applies to the leading-order vacuum atmospheric approximation; matter effects will modify the numerical coefficients but do not alter the qualitative scaling behavior within the narrow-window regime.

\section{Phase Correction to Common Phase Offset Pairings in Vacuum}
\label{app:phase_correction}

As demonstrated in Table~\ref{tab:vac_pairing_validation}, the integrated pairing residual remains an excellent approximation to the full spectral residual within the AM model, even for relatively narrow windows. The discrepancy with the exact three-flavor results therefore originates primarily from the perturbative description of the spectral coefficients, rather than from the integration procedure itself.

In vacuum, using the exact propagation amplitudes, the ratio $A/B$ can be written as
\begin{equation}
\frac{A_{\rm exact}^{\rm vac}}{B_{\rm exact}^{\rm vac}}
=
-c_{12}^2\cot\big[(1-\epsilon)\Delta\big]
-s_{12}^2\cot\Delta.
\end{equation}
Expanding this expression to first order in $\epsilon$ away from oscillation nodes, we obtain
\begin{align}
\frac{A_{\rm exact}^{\rm vac}}{B_{\rm exact}^{\rm vac}}
&=
-\cot\Delta
-\epsilon c_{12}^2 \Delta \csc^2\Delta
+\mathcal{O}(\epsilon^2)
\nonumber
\\
&=
-\cot\big[(1-\epsilon c_{12}^2)\Delta\big]
+\mathcal{O}(\epsilon^2).
\end{align}
Although the correction to $A/B$ is small, it breaks the exact collinearity of the CP-dependent spectral vectors at the originally paired energy points. This effect becomes especially important for the spectral residual in the narrow-window limit. We therefore introduce an effective phase
\begin{equation}
\widetilde{\Delta}
\equiv (1-\epsilon c_{12}^2)\Delta,
\label{eq:effective_phase_vac}
\end{equation}
and enforce the common-phase-offset condition on $\widetilde{\Delta}$ instead of the bare oscillation phase $\Delta$.

For the pairing of the first and second oscillation maxima, we keep the center of the first window unchanged and introduce a phase shift $\delta_c$ for the second window:
\begin{equation}
\Delta_1=\frac{\pi}{2}+\eta,
\qquad
\Delta_2'=\frac{3\pi}{2}+\delta_c+\eta.
\end{equation}
Requiring $(1-\epsilon c_{12}^2)(\Delta_2'-\Delta_1)=\pi$ yields
\begin{equation}
\delta_c
=
\frac{\pi\epsilon c_{12}^2}{1-\epsilon c_{12}^2}
= 0.06616.
\label{eq:phase_shift_vac}
\end{equation}
As a minimal correction to the analytical integrated pairing residual, we replace $\Delta_2$ by $\Delta_2'$ in Eq.~\eqref{eq:R_int_AM_vac}, preserving the original functional form:
\begin{equation}
\begin{aligned}
R_{\rm int,AM,corr}^{\rm vac}(H)
={}&4c_{13}^4 s_{13}^4
(\Delta_2'-\Delta_1)^2
\int_{-H}^{H}
\frac{\cos^4\eta}{\Delta_1^2+(\Delta_2')^2}
\\
&\quad\times
\left(
1+\frac{\sigma_0^2 \Delta_1 \Delta_2'}{4c_{13}^2\cos^2\eta}
\right)^2 {\rm d}\eta.
\end{aligned}
\label{eq:R_int_corr_vac}
\end{equation}

The same phase-correction strategy applies to the pairing of neutrino and antineutrino appearance channels. In that case, the corrected pairing condition reads
\begin{equation}
\widetilde{\Delta}_\nu
+\widetilde{\Delta}_{\bar\nu}
=(n+m+1)\pi.
\end{equation}
For pairing at the first oscillation maximum with $m=n=0$, the total required phase correction matches Eq.~\eqref{eq:phase_shift_vac}. To maintain symmetry between the two appearance channels, we distribute the correction equally:
\begin{equation}
\Delta_\nu'
=\frac{\pi}{2}+\frac{\delta_c}{2}+\eta,
\qquad
\Delta_{\bar\nu}'
=\frac{\pi}{2}+\frac{\delta_c}{2}-\eta.
\end{equation}
Equation~\eqref{eq:R_int_AM_vac_nunubar} then becomes
\begin{equation}
\begin{aligned}
R_{\rm int,AM,corr}^{\rm vac,\nu\bar\nu}(H)
={}&4c_{13}^4 s_{13}^4
(\Delta_\nu'+\Delta_{\bar\nu}')^2
\int_{-H}^{H}
\frac{\cos^4\eta}{(\Delta_\nu')^2+(\Delta_{\bar\nu}')^2}
\\
&\quad\times
\left(
1-\frac{\sigma_0^2 \Delta_\nu' \Delta_{\bar\nu}'}{4c_{13}^2\cos^2\eta}
\right)^2 {\rm d}\eta.
\end{aligned}
\label{eq:R_int_AM_vac_nunubar_corr}
\end{equation}

As shown in Table~\ref{tab:vac_phase_correction}, the phase correction substantially improves agreement with the exact three-flavor results for both pairing types, especially in the narrow-window regime. Over the tested range $0.001\le H\le 1.0$, the relative deviations of the corrected AM integrals remain below $1\%$ for the $\nu_{1st}+\nu_{2nd}$ pairing and below $2.1\%$ for the $\nu_{1st}+\bar\nu_{1st}$ pairing. Even within the dominant atmospheric approximation, the relative deviations stay below $15\%$ and $5\%$, respectively.

\begin{table}[htbp]
\centering
\caption{
Comparison of the phase-corrected integrated pairing residuals with the exact three-flavor spectral residuals evaluated over the corresponding corrected phase windows.
Each entry is the ratio $R_{\rm model}/R_{\rm exact}$, expressed as a percentage.
}
\label{tab:vac_phase_correction}
\begin{tabular}{c|cc|cc}
\hline\hline
 & \multicolumn{2}{c|}{$\nu_{1st}+\nu_{2nd}$} & \multicolumn{2}{c}{$\nu_{1st}+\bar\nu_{1st}$} \\
$H$ & $\frac{R_{\rm int,atm,corr}^{\rm vac}}{R_{\rm exact,corr}^{\rm vac}}$
& $\frac{R_{\rm int,AM,corr}^{\rm vac}}{R_{\rm exact,corr}^{\rm vac}}$
& $\frac{R_{\rm int,atm,corr}^{\rm vac}}{R_{\rm exact,corr}^{\rm vac}}$
& $\frac{R_{\rm int,AM,corr}^{\rm vac}}{R_{\rm exact,corr}^{\rm vac}}$
\\
\hline
0.001 & 88.59 & 100.59 & 104.83 & 100.17 \\
0.01  & 88.53 & 100.53 & 104.82 & 100.16 \\
0.05  & 88.52 & 100.52 & 104.82 & 100.15 \\
0.10  & 88.50 & 100.52 & 104.80 & 100.13 \\
0.20  & 88.40 & 100.51 & 104.72 & 100.02 \\
0.30  & 88.25 & 100.48 & 104.59 &  99.86 \\
0.40  & 88.03 & 100.43 & 104.43 &  99.64 \\
0.60  & 87.40 & 100.26 & 104.02 &  99.11 \\
0.80  & 86.48 &  99.89 & 103.58 &  98.53 \\
1.00  & 85.25 &  99.16 & 103.13 &  97.98 \\
\hline\hline
\end{tabular}
\end{table}

\section{Phase-Width Expansion and Higher-Order Matter Corrections}
\label{app:matter_width_expansion}
In this Appendix, we develop the phase-width expansion of the integrated pairing residual and extend the matter expansion to second order for neutrino--antineutrino
pairings. Both analyses involve normalized integrals of the form
\begin{align}
    F(H)
    \equiv
    \frac{
        \displaystyle\int_{-H}^{H}
        R_{\rm pair,atm}^{\rm vac}(\eta)f(\eta)\,{\rm d}\eta
    }{
        \displaystyle\int_{-H}^{H}
        R_{\rm pair,atm}^{\rm vac}(\eta)\,{\rm d}\eta
    },
    \label{eq:normalized_pairing_integral}
\end{align}
where $f(\eta)$ denotes the corresponding coefficient function in the matter expansion.
To investigate the leading $H$ behavior of the normalized matter corrections, we expand both the numerator and denominator in powers of $H$, giving
\begin{align}
    F(H)
    ={}&f(0)
    +\frac{H^2}{6}
    \Bigg[
        f''(0)
        +2\frac{
            (R_{\rm pair,atm}^{\rm vac})'(0)
        }{
            R_{\rm pair,atm}^{\rm vac}(0)
        }f'(0)
    \Bigg]
    \nonumber\\
    &+\mathcal{O}(H^4),
    \label{eq:normalized_narrow_window_expansion}
\end{align}
provided that the functions are sufficiently smooth around $\eta=0$ and
$R_{\rm pair,atm}^{\rm vac}(0)\neq 0$. In particular, when the vacuum pairing residual is an even function of $\eta$, the expansion reduces to
\begin{align}
    F(H)
    =
    f(0)+\frac{H^2}{6}f''(0)
    +\mathcal{O}(H^4).
    \label{eq:normalized_narrow_window_even}
\end{align}

Alternatively, when direct analytical differentiation becomes cumbersome, the coefficient of $H^2$ can be evaluated semi-analytically through the limit
\begin{align}
    c_2
    =
    \lim_{H\to0}
    \frac{F(H)-F(0)}{H^2},
    \label{eq:phase_width_coefficient_limit}
\end{align}
where $F(0)\equiv\lim_{H\to0}F(H)=f(0)$. This approach requires only numerical evaluation of the analytically constructed integrals at small values of $H$.

\subsection{Expansion of the Integrated Pairing Residual}
\label{app:3_3_2_app}
We first consider the pairing of the first and second oscillation maxima discussed in Sec.~\ref{sec:1_2_pairing_msw}. To investigate the leading $H$ behavior of the matter corrections associated with the two oscillation maxima, we rewrite the normalized integrated pairing residual as
\begin{align}
    \frac{R_{\rm int,atm}^{\rm MSW}(H)}
    {R_{\rm int,atm}^{\rm vac}(H)}
    =
    1+\beta_1 F_1(H)-\beta_2 F_2(H)
    +\mathcal{O}(\beta^2),
\end{align}
where $F_1(H)$ and $F_2(H)$ take the form of Eq.~\eqref{eq:normalized_pairing_integral}, with the corresponding coefficient functions given by
\begin{align}
    f_1(\eta)
    &=
    2g(\Delta_1)
    \left(
        \frac{\Delta_2}{\pi}
        +\frac{\Delta_2^2}
        {\Delta_1^2+\Delta_2^2}
    \right),
    \\
    f_2(\eta)
    &=
    2g(\Delta_2)
    \left(
        \frac{\Delta_1}{\pi}
        -\frac{\Delta_1^2}
        {\Delta_1^2+\Delta_2^2}
    \right).
\end{align}
Unlike the neutrino--antineutrino pairing around the first oscillation maximum, the vacuum pairing residual in this configuration is not an even function of $\eta$. In particular, we obtain
\begin{align}
    \frac{
        (R_{\rm pair,atm}^{\rm vac})'(0)
    }{
        R_{\rm pair,atm}^{\rm vac}(0)
    }
    =-\frac{8}{5\pi}.
\end{align}
Evaluating the corresponding derivatives yields
\begin{align}
    F_1(H)
    ={}&\frac{48}{5\pi}
    \left[
        1+
        \left(
            \frac{913}{450\pi^2}-\frac{77}{360}
        \right)H^2
    \right]
    \nonumber\\
    &+\mathcal{O}(H^4),
    \\
    F_2(H)
    ={}&\frac{8}{15\pi}
    \left[
        1+
        \left(
            \frac{3}{20}-\frac{593}{675\pi^2}
        \right)H^2
    \right]
    \nonumber\\
    &+\mathcal{O}(H^4).
\end{align}
Consequently, the normalized integrated pairing residual becomes
\begin{align}
    \frac{R_{\rm int,atm}^{\rm MSW}(H)}
    {R_{\rm int,atm}^{\rm vac}(H)}
    ={}&1+\frac{8}{15\pi}
    \Big[
        18\beta_1(1-0.008H^2)
        \nonumber\\
        &\qquad
        -\beta_2(1+0.061H^2)
    \Big]
    \nonumber\\
    &+\mathcal{O}(\beta H^4,\beta^2).
\end{align}
The coefficients of $H^2$ are also reproduced by the semi-analytical approach described in Eq.~\eqref{eq:phase_width_coefficient_limit}.

\subsection{Second-Order Matter Corrections to Neutrino--Antineutrino Pairings}
\label{app:3_3_3_app}
As demonstrated in Sec.\ref{sec:nu_barnu_pair}, the first-order matter correction to the integrated pairing residual vanishes when neutrinos and antineutrinos propagate along the same baseline. Motivated by this cancellation, we extend the matter expansion to second order under the dominant atmospheric approximation.

Rather than deriving an explicit expression for the entire integrated pairing residual, we focus on its relative modification with respect to the vacuum result and seek a compact analytical expression through a narrow-window expansion.
For the pairing around the first vacuum oscillation maximum, we introduce the following dimensionless phase-dependent quantities:
\begin{align}
    p_\nu
    &\equiv
    \frac{\Delta_{\bar{\nu}}^2}
    {\Delta_\nu^2+\Delta_{\bar{\nu}}^2}
    =\frac12-\frac{2\pi\eta}{\pi^2+4\eta^2},
    \\
    p_{\bar{\nu}}
    &\equiv
    \frac{\Delta_\nu^2}
    {\Delta_\nu^2+\Delta_{\bar{\nu}}^2}
    =\frac12+\frac{2\pi\eta}{\pi^2+4\eta^2},
    \\
    r_\nu
    &\equiv\frac{\Delta_{\bar{\nu}}}{\pi}
    =\frac12-\frac{\eta}{\pi},
    \\
    r_{\bar{\nu}}
    &\equiv\frac{\Delta_\nu}{\pi}
    =\frac12+\frac{\eta}{\pi}.
\end{align}
Extending Eqs.~\eqref{eq:DB_msw_expansion} and \eqref{eq:B_msw_expansion} to second order in the matter phase, we obtain
\begin{align}
    \frac{D_{\rm atm}^{\rm MSW}}
    {B_{\rm AM}^{\rm MSW}}
    ={}&\frac{c_{13}^2}{\sigma_0\Delta}
    \Bigg[
        1+g\beta+\left(\frac{g}{\Delta}-\frac13\right)
        \beta^2+\mathcal{O}(\beta^3)
    \Bigg],
    \\
    B_{\rm AM}^{\rm MSW}
    ={}&B_{\rm AM}^{\rm vac}
    \Bigg[
        1+g\beta+\left(\frac{g}{\Delta}-\frac23\right)
        \beta^2+\mathcal{O}(\beta^3)
    \Bigg].
\end{align}
For convenience, we also introduce the signed matter phases $\widetilde{\beta}_\nu=\beta_\nu$ and $\widetilde{\beta}_{\bar{\nu}}=-\beta_{\bar{\nu}}$, so that expressions can be written in the following summation forms. Then, the spectral amplitude factor can be expanded as
\begin{align}
    &\frac{B_\nu^2B_{\bar{\nu}}^2}
    {B_\nu^2+B_{\bar{\nu}}^2}
    \nonumber\\
    ={}&4s_{13}^4\sigma_0^2\cos^4\eta
    \frac{\Delta_\nu^2\Delta_{\bar{\nu}}^2}
    {\Delta_\nu^2+\Delta_{\bar{\nu}}^2}
    \nonumber\\
    &\times\Bigg[
        1+2\sum_i p_i g_i\widetilde{\beta}_i
        \nonumber\\
        &+\sum_i p_i
        \left(
            g_i^2+\frac{2g_i}{\Delta_i}-\frac43
        \right)\widetilde{\beta}_i^2
        \nonumber\\
        &-4p_\nu p_{\bar{\nu}}
        (g_\nu\beta_\nu
        +g_{\bar{\nu}}\beta_{\bar{\nu}})^2
        +\mathcal{O}(\beta^3)
    \Bigg].
    \label{eq:B_factor_second_order}
\end{align}
Meanwhile, the difference between the ratios $D/B$ in the two appearance channels becomes
\begin{align}
    &\frac{D_\nu}{B_\nu}
    -\frac{D_{\bar{\nu}}}{B_{\bar{\nu}}}
    \nonumber\\
    ={}&\frac{\pi c_{13}^2}
    {\sigma_0\Delta_\nu\Delta_{\bar{\nu}}}
    \Bigg[
        1+\sum_i r_i g_i\widetilde{\beta}_i
        \nonumber\\
        &+\sum_i r_i
        \left(\frac{g_i}{\Delta_i}-\frac13\right)
        \widetilde{\beta}_i^2
        +\mathcal{O}(\beta^3)
    \Bigg].
    \label{eq:DB_nunubar_second_order}
\end{align}
Combining the above expressions with Eq.~\eqref{eq:pair_residual_ratio}, and recalling $R_{\rm pair,atm}^{\rm vac,\nu\bar{\nu}}$ in Eq.\eqref{eq:R_pair_atm_nu_nubar}, we obtain the normalized point-wise pairing residual
\begin{align}
    \frac{R_{\rm pair,atm}^{\rm MSW,\nu\bar{\nu}}}
    {R_{\rm pair,atm}^{\rm vac,\nu\bar{\nu}}}
    ={}&1+2\sum_i(p_i+r_i)g_i\widetilde{\beta}_i
    \nonumber\\
    &+\left[
        \sum_i(2p_i+r_i)g_i\widetilde{\beta}_i
    \right]^2
    \nonumber\\
    &+\sum_i\Bigg[
        \frac{2(p_i+r_i)g_i}{\Delta_i}
        -3p_i g_i^2
        \nonumber\\
        &\qquad-\frac{4p_i+2r_i}{3}
    \Bigg]\widetilde{\beta}_i^2
    +\mathcal{O}(\beta^3).
    \label{eq:R_pair_atm_second_order}
\end{align}
Since the vacuum pairing residual is an even function of $\eta$, we apply Eq.~\eqref{eq:normalized_narrow_window_even} to the coefficients of the matter expansion in Eq.~\eqref{eq:R_pair_atm_second_order}, obtaining
\begin{align}
    \frac{R_{\rm int,atm}^{\rm MSW,\nu\bar{\nu}}(H)}
    {R_{\rm int,atm}^{\rm vac,\nu\bar{\nu}}(H)}
    ={}&1+C_1(H)(\beta_\nu-\beta_{\bar{\nu}})
    \nonumber\\
    &+C_2(H)(\beta_\nu-\beta_{\bar{\nu}})^2
    \nonumber\\
    &+C_3(H)(\beta_\nu+\beta_{\bar{\nu}})^2
    +\mathcal{O}(\beta^3),
    \label{eq:R_int_atm_second_order}
\end{align}
where
\begin{align}
    C_1(H)
    ={}&\frac4\pi
    +\left(
        \frac{40}{3\pi^3}-\frac2\pi
    \right)H^2
    +\mathcal{O}(H^4),
    \\
    C_2(H)
    ={}&\frac{10}{\pi^2}-\frac12
    \nonumber\\
    &+\left(
        \frac{68}{\pi^4}
        -\frac{22}{3\pi^2}
        -\frac14
    \right)H^2
    +\mathcal{O}(H^4),
    \\
    C_3(H)
    ={}&\frac1{\pi^2}-\frac12
    \nonumber\\
    &+\left(
        \frac{268}{3\pi^4}
        -\frac{40}{3\pi^2}
        +\frac12
    \right)H^2
    +\mathcal{O}(H^4).
    \label{eq:C_coefficients_second_order}
\end{align}
As a semi-analytical cross-check, we evaluate the limit in Eq.~\eqref{eq:phase_width_coefficient_limit} for each coefficient, obtaining
\begin{align}
\frac{R_{\mathrm{int,atm}}^{\mathrm{MSW,\nu\bar{\nu}}}(H)}
     {R_{\mathrm{int,atm}}^{\mathrm{vac,\nu\bar{\nu}}}(H)}
&\simeq 1
+ (1.273 - 0.207H^2)
  (\beta_\nu - \beta_{\bar{\nu}})
\nonumber\\
&\quad + (0.513 - 0.295H^2)
  (\beta_\nu - \beta_{\bar{\nu}})^2
\nonumber\\
&\quad - (0.399 - 0.0661H^2)
  (\beta_\nu + \beta_{\bar{\nu}})^2.
\end{align}
\bibliography{mybibfile}
\end{document}